\documentclass[12pt]{article}

\usepackage[margin=1in]{geometry}
\usepackage[T1]{fontenc}
\usepackage{amsmath}
\usepackage{txfonts}
\usepackage{graphicx}
\usepackage[super,sort&compress,comma]{natbib}
\usepackage{caption}
\usepackage{booktabs}
\usepackage{placeins}
\usepackage{xcolor}
\usepackage[hidelinks]{hyperref}

\DeclareCaptionLabelSeparator{bar}{\space$|$\space}
\renewcommand{\figurename}{Fig.}

\newcommand{\Msun}{M_\odot}

\newcommand{\Req}{R_{\rm eq}}
\newcommand{\km}{\,\mathrm{km}}
\makeatletter
\def\HC@first#1#2#3#4{#1}
\newcommand{\refn}[1]{\@ifundefined{b@#1}{\textbf{?}}{\expandafter\expandafter\expandafter\HC@first\csname b@#1\endcsname}}
\makeatother

\allowdisplaybreaks

\begin{document}

\begin{center}
{\LARGE\bfseries Multiwavelength constraints on a massive neutron star and its magnetosphere\par}
\vspace{12pt}
{\large Chun Huang$^{1}$\par}
\vspace{6pt}
{\small $^{1}$Department of Physics, Washington University in St. Louis, St. Louis, MO 63130, USA\par}
\end{center}

\vspace{12pt}
\noindent\textbf{%
Neutron-star cores reach densities where quantum chromodynamics may permit a phase transition to deconfined quark matter. Radius measurements at known masses, particularly for massive neutron stars, constrain the dense-matter equation of state and can test this possibility.\cite{LattimerPrakash2001,OzelFreire2016}. Relativistic effects imprint stellar mass and radius on X-ray pulsations from surface hot spots\cite{Watts2016,Bogdanov2019}. Magnetospheric currents are thought to heat these spots, linking their distribution to the magnetic geometry probed by radio polarization and gamma rays. Here we jointly model X-ray pulses and radio polarization of the two-solar-mass pulsar PSR J0740+6620, linking surface heating to currents in a force-free magnetosphere. Radio polarization restricts the field geometry, excluding large-radius solutions permitted by X-rays alone. We infer an equatorial radius of $11.6\pm0.6$\,km, reducing the probability of a radius above 14\,km from 18\% to 0.1\% and halving the upper credible limit on pressure at three times nuclear saturation density. However, two tightly constrained magnetic configurations remain. Three-dimensional force-free simulations of representative geometries predict gamma-ray peak separations of 0.464 and 0.482 cycles. The Fermi-LAT measurement of $0.4622\pm0.0029$ cycles strongly favors the first configuration, without entering the joint inference. Multiwavelength observations thus link a dense-matter constraint to an independently testable reconstruction of the pulsar magnetosphere.
}

\vspace{12pt}

The cores of neutron stars reach several times nuclear saturation density, where quantum chromodynamics may permit a first-order phase transition to deconfined quark matter \cite{Annala_2020,Baym_2018}. Because different forms of matter resist gravitational compression differently, a star's radius at known mass probes dense matter\cite{LattimerPrakash2001,OzelFreire2016}, especially in stars approaching two solar masses \cite{Demorest2010,Antoniadis2013}. 
Such radii are most commonly inferred from thermal X-ray pulsations emitted by localized surface hotspots. These pulses encode mass and radius through relativistic effects but also depend on hotspot geometry and temperature distribution \cite{Watts2016,Bogdanov2019}.

In rotation-powered pulsars, returning energetic particles can heat the magnetic polar caps, creating X-ray hotspots \cite{RudermanSutherland1975,HardingMuslimov2001}. 
Modern magnetospheric models predict currents along open field lines for inclined, displaced and multipolar fields \cite{Gralla2017,Lockhart2019,HuangChen2025,Huang_2026}.
Given the field geometry and heating parameters, a current-based prescription then determines hotspot positions, sizes and temperature distributions rather than fitting them independently. Thermal X-rays from the surface, radio emission from the inner magnetosphere and gamma rays from the outer magnetosphere arise in different regions but reflect a common magnetic geometry. In the rotating-vector model \cite{RadhakrishnanCooke1969,P_tri_2016}, the position angle (PA) of linear polarization traces the sky-plane orientation of the magnetic meridian as the star rotates.  Joint X-ray and radio modeling can thus constrain stellar compactness and magnetic structure together.  We leave gamma-ray observations out of the joint fit, using their pulse-peak separation as an independent test of whether the inferred magnetic geometry also describes the outer magnetosphere, where the gamma rays originate.
Previous studies instead reconstructed candidate fields from hotspot configurations obtained through phenomenological X-ray analyses, comparing them with radio and gamma-ray observations \cite{Chen_2020,Petri2023,Petri2025,Petri2026J0437}. Because the hotspots were fixed inputs rather than linked to the field in a joint fit, those studies could not infer magnetic structure and surface emission simultaneously within the same physical model. Related studies have developed force-free models of multiwavelength emission, incorporated radio polarization constraints as priors, or used neural networks to accelerate magnetic-field inference \cite{Petri2024FF,Qi2026,Taiyebah2026}. None of these studies, however, has established a coherent framework that jointly infers stellar mass, radius and magnetic geometry from multi-wavelength observations while physically linking magnetospheric currents to surface heating. Here, we achieve this by coupling a force-free-current-informed hotspot model directly to X-ray and radio observations within a joint Bayesian inference.

PSR J0740+6620 (J0740) is the most massive neutron star with a measured radius. It orbits a white dwarf whose gravity produces a Shapiro delay in its radio pulses; the delay was first measured in ref.~\refn{Cromartie2020}, and refined timing constrains its mass to $M=2.08\pm0.07\,\Msun$ and the orbital inclination (ref.~\refn{Fonseca_2021}).  Analyses of its thermal X-ray pulsations observed by the Neutron Star Interior Composition Explorer (NICER) \cite{Gendreau2016}, together with XMM-Newton data, have yielded radius posteriors with extended tails toward large radii using phenomenological hotspot
models\cite{Riley2021,Miller2021,Salmi_2024,Dittmann2024}. 
Building on our X-ray-only analysis with a magnetospheric-current-based hotspot model \cite{Huang2026j0740}, we jointly infer the mass, radius and magnetic geometry of J0740 from X-ray pulse profiles and radio polarization, comparing the results with an otherwise identical X-ray-only analysis. Radio observations constrain the common field geometry and thereby indirectly suppress large-radius solutions. We then independently test the surviving magnetic configurations against gamma-ray observations, identifying the geometry favored by all three signals. This establishes a unified observational picture of a massive neutron star, connecting constraints on its dense interior, surface heating and global magnetosphere within a single physical framework.

\begin{figure}[!htbp]
\centering
\includegraphics[width=\linewidth]{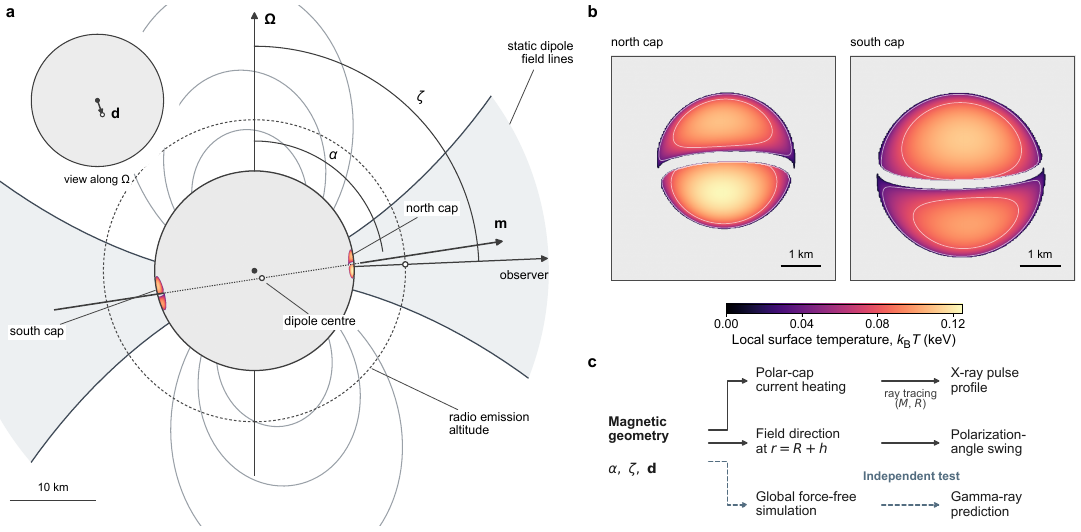}
\caption{\textbf{A common magnetic geometry links X-ray, radio and gamma-ray emission.} 
\textbf{a,} Geometry of the highest-likelihood joint solution, drawn to scale in the plane containing the spin axis $\boldsymbol\Omega$ and magnetic axis $\boldsymbol m$. The dipole centre (open circle) is displaced from the stellar centre (filled circle) by $\boldsymbol d$; the inset shows $\boldsymbol d$ viewed along $\boldsymbol\Omega$. $\alpha$ is the magnetic inclination and $\zeta$ the viewing angle. Lines show the static displaced-dipole field, and shading marks the bundles of field lines that cross the light cylinder. The radio PA is evaluated where the line of sight meets the dashed circle of radius $\Req+h$. \textbf{b,} Surface temperatures of the north and south magnetic caps of the same solution on a common colour scale. Scale bars, 1\,km. \textbf{c,} Schematic of the modeling framework. The magnetic geometry ($\alpha$, $\boldsymbol d$) and viewing angle $\zeta$ enter the joint X-ray and radio inference: polar-cap current heating and relativistic ray tracing predict the X-ray pulse profile, which also depends on $M$ and $\Req$, while the displaced-dipole polarization geometry evaluated at $r=\Req+h$ determines the radio PA. The dashed pathway represents an independent test: the inferred magnetic geometry is evolved in a global force-free simulation to predict gamma-ray emission, without including the gamma-ray observations in the joint fit.}
\label{fig:model}
\end{figure}

Figure~\ref{fig:model} illustrates our joint modeling framework, showing a highest-likelihood magnetic configuration and how its field connects to the X-ray and radio observables. We describe the stellar magnetic field as a dipole inclined by $\alpha$ to the spin axis and displaced from the stellar centre by a vector $\boldsymbol d$. The displacement makes the magnetic poles non-antipodal and changes the locations and shapes of the polar caps, the surface footprints of open magnetic field lines. For each field configuration, we calculate the polar-cap currents using analytical results for force-free magnetospheres, in which plasma inertia is negligible\cite{Gralla2017,Lockhart2019,Huang_2026}, and use a current-based heating prescription to obtain the surface temperature map. A hydrogen-atmosphere emission model \cite{Ho2009} and relativistic ray tracing from an oblate star\cite{Morsink_2007,Bogdanov2019} then predict energy-resolved X-ray pulsations, which encode the mass $M$ and equatorial radius $\Req$ through relativistic light propagation and stellar rotation. For radio polarization, we use the displaced-dipole rotating-vector model\cite{P_tri_2016}, in which the PA is computed from the sky-projected magnetic-meridian geometry at an effective height $h$ above the surface. The X-ray and radio calculations share $\alpha$, $\boldsymbol d$, $\Req$ and the viewing angle $\zeta$. The radio model additionally includes $h$ and four nuisance parameters describing the PA zero point, radio phase offset, intrinsic PA scatter and orthogonal polarization modes (Methods).

\begin{figure}[!htbp]
\centering
\includegraphics[width=\linewidth]{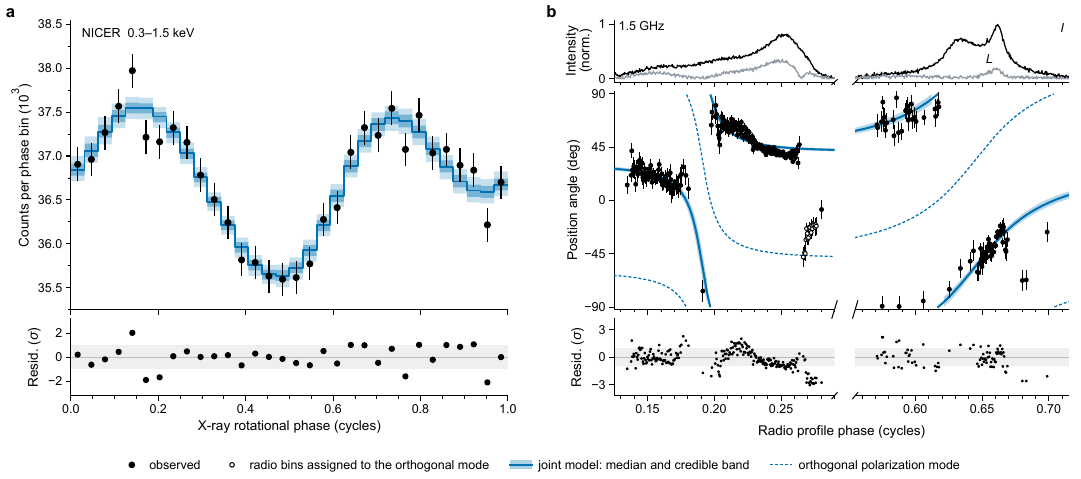}
\caption{\textbf{Joint fit to the X-ray pulsations and the radio polarization.}
\textbf{a,} NICER counts in 32 rotational-phase bins at 0.3--1.5\,keV, with $\sqrt{N}$ errors. The line and bands show the posterior median and the 68\% and 95\% credible intervals of the predicted counts, including the fitted background. Lower panel, residuals $(D-M)/\sqrt{M}$ of the highest-likelihood joint solution, where $D$ and $M$ are the observed and predicted counts. \textbf{b,} Total intensity $I$ and linearly polarized intensity $L$ at 1.5\,GHz, normalized to the peak of $I$ (top), and the PA of the 312 phase bins used in the fit (middle). The solid curve and band show the posterior median and 95\% credible interval of the model PA; the dashed curve is the orthogonal mode, and open symbols mark bins more likely to belong to it. The phase axis is broken; no fitted bins lie in the omitted ranges. Lower panel, PA residuals perpendicular to the model in the $Q$--$U$ plane, in units of the combined measurement noise and fitted intrinsic scatter. The relative X-ray--radio phase offset is fitted independently.}
\label{fig:fit}
\end{figure}

We fit the NICER energy-resolved pulse profile and the XMM-Newton spectra of ref.~\refn{Salmi_2024}, together with the Stokes $Q$ and $U$ of the 1.5-GHz radio polarization profile observed with the Green Bank Telescope\cite{Wahl_2022}. Both analyses incorporate the correlated constraints on mass and orbital inclination from Shapiro-delay measurement, identifying the latter with the viewing angle $\zeta$ under the assumption of spin--orbit alignment (ref.~\refn{Fonseca_2021}). The joint model reproduces both the X-ray modulation and the radio PA swings of the main pulse and interpulse with a common magnetic geometry (Fig.~\ref{fig:fit}). The mean squared normalized residuals are 0.95 for the 3,840 NICER energy--phase bins and 1.06 for the 312 radio bins (Extended Data Fig.~\ref{ed:residuals}); all 21 parameters are listed in Extended Data Table~\ref{tab:priors}.

\begin{figure}[!htbp]
\centering
\includegraphics[width=\linewidth]{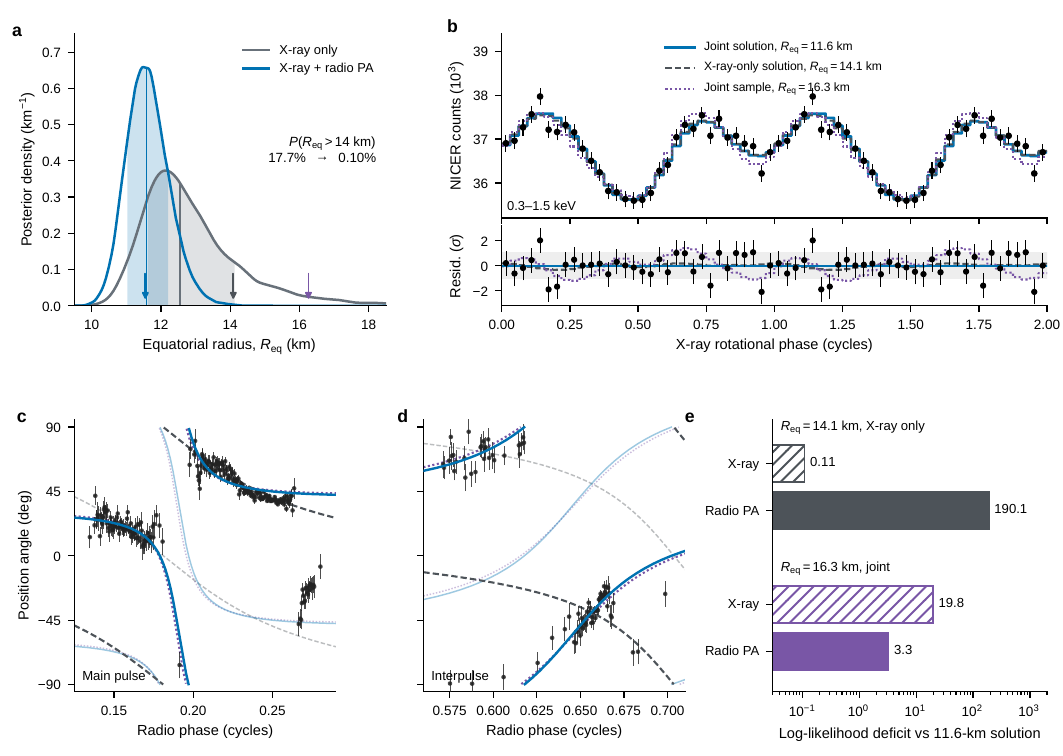}
\caption{\textbf{Large-radius neutron stars cannot reproduce both signals with the same magnetic geometry.} \textbf{a,} Posterior distributions of the equatorial radius from the X-ray-only (grey) and joint X-ray and radio-PA (blue) inferences. Shading marks the central 68\% credible intervals and vertical lines the medians; arrows mark the radii of the three solutions in \textbf{b}--\textbf{e}. \textbf{b,} NICER counts at 0.3--1.5\,keV (two cycles), with $\sqrt{N}$ errors, and the counts predicted by the highest-likelihood joint solution ($\Req=11.6$\,km; blue), the highest-likelihood X-ray-only solution between 14 and 15\,km ($\Req=14.1$\,km; grey dashed) and the highest-likelihood joint sample between 16 and 17\,km ($\Req=16.3$\,km; purple dotted). Lower panel, residuals of the data relative to the joint solution (points) and differences of the other two predictions from it (lines), in units of $\sqrt N$. \textbf{c,d,} Measured PA in the main pulse (\textbf{c}) and interpulse (\textbf{d}), with the PA of the same three geometries after optimizing the five radio parameters for each; faint curves show the orthogonal mode. \textbf{e,} Log-likelihood deficits of the 14.1-km solution and the 16.3-km sample relative to the 11.6-km solution, for the X-ray data (hatched) and the radio PA (filled). All comparisons are made within the displaced-dipole model of Fig.~\ref{fig:model}.}
\label{fig:radius}
\end{figure}

The joint fit strongly disfavors large-radius solutions that remain viable with X-rays alone (Fig.~\ref{fig:radius}). For example, the highest-likelihood X-ray-only solution between 14 and 15\,km has $\Req=14.1\km$, 22\% larger than the best joint solution at $11.6\km$. Yet their predicted NICER pulse profiles differ by at most $0.3\sigma$ in any phase bin, with an X-ray log-likelihood difference of only 0.1 (Fig.~\ref{fig:radius}b). The 14.1-km configuration, however, fails to reproduce the radio PA swing: even after optimizing all five radio parameters, its PA log-likelihood remains lower by 190 relative to the best joint solution (Fig.~\ref{fig:radius}c--e). Conversely, large-radius configurations that fit the radio polarization can be found, but at the expense of the X-ray fit. The best joint sample between 16 and 17\,km has a PA log-likelihood deficit of only 3.3, but loses 19.8 in X-ray log-likelihood relative to the best joint solution (Fig.~\ref{fig:radius}b,e). Thus, within the adopted model, large-radius configurations can reproduce either signal separately, but not both with the same magnetic field.

As a result, the large-radius tail of the posterior is strongly suppressed (Fig.~\ref{fig:radius}a). Including radio polarization reduces the probability of $\Req>14\km$ from 17.7\% to 0.10\%, and that of $\Req>13\km$ from 37\% to 2\%. The joint inference gives $\Req=11.59^{+0.64}_{-0.57}\km$ (median and central 68\% credible interval) and $M=2.07\pm0.07\,\Msun$, corresponding to a compactness $GM/(\Req c^2)=0.264^{+0.011}_{-0.012}$, compared with the X-ray-only radius of $\Req=12.55^{+1.59}_{-0.93}\km$. The 95\% credible interval narrows from 10.92--16.74\,km to 10.53--12.95\,km (Extended Data Fig.~\ref{ed:massradius}). Both analyses use identical radius and timing priors, and the posteriors of $M$ and $\zeta$ remain nearly unchanged (Extended Data Table~\ref{tab:priors} and Extended Data Fig.~\ref{ed:information}b). The improved radius constraint therefore arises from radio polarization restricting the magnetic geometries compatible with the X-ray pulsations.

The radius constraint does not arise simply from the tighter magnetic inclination: reweighting the X-ray-only posterior to match the joint $\alpha$ distribution still leaves $P(\Req>14\km)=18.7\%$ (Extended Data Fig.~\ref{ed:information}c). For a nearly equatorial line of sight, shifting the heated regions away from the equator can compensate for the stronger X-ray modulation associated with weaker light bending at larger radius, radio polarization breaks this compensation by restricting the displacement direction. The radio PA constrains the orientation of the dipole displacement perpendicular to the magnetic axis, through a ratio of its two transverse components that is unaffected by the assumed radio emission height (Methods). The same displacement $\boldsymbol d$ determines the positions and shapes of the heated polar caps, but the large-radius configurations that reproduce the X-ray pulsations require a displacement orientation incompatible with the radio PA swing
(Extended Data Fig.~\ref{ed:information}d). The suppression of large-radius solutions persists when accounting for correlated radio PA residuals or allowing separate emission heights for the main pulse and interpulse (Extended Data Fig.~\ref{ed:robustness}b).

\begin{figure}[!htbp]
\centering
\includegraphics[width=\linewidth]{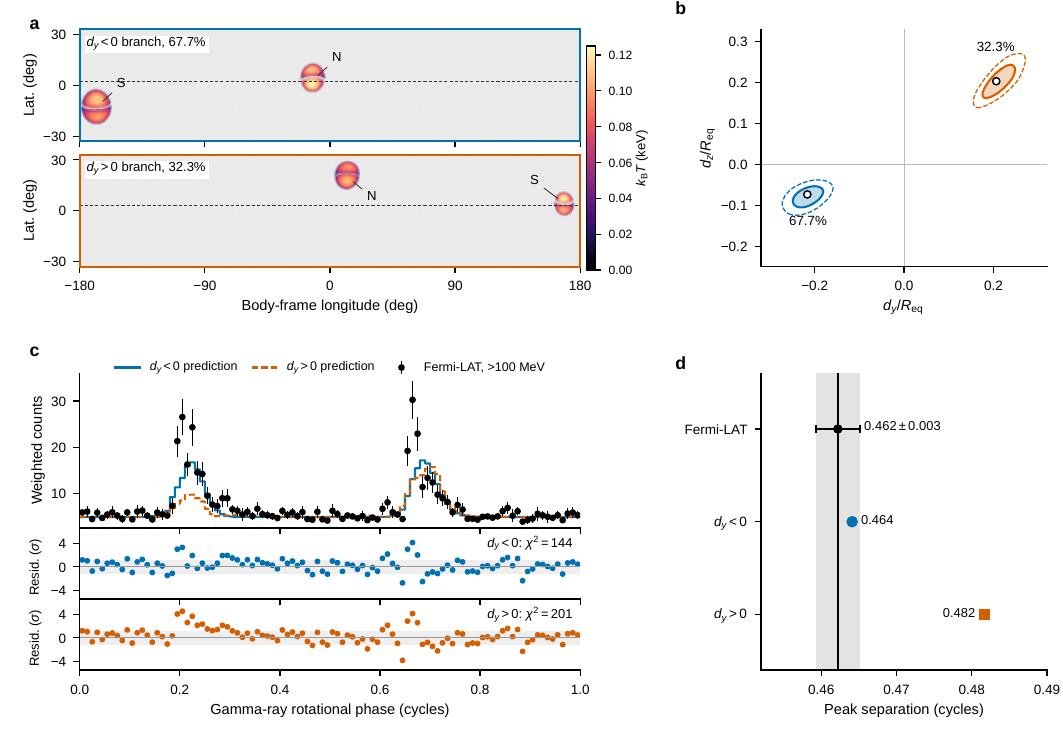}
\caption{\textbf{The two magnetic branches and their gamma-ray predictions.} \textbf{a,} Surface temperature of the highest-likelihood solution of each branch in body-frame longitude and latitude. N and S mark the north and south magnetic caps; dashed lines mark the latitude of the observer. Light grey marks $k_{\rm B}T<0.005$\,keV. \textbf{b,} Joint posterior of the displacement components $d_y/\Req$ and $d_z/\Req$. Contours enclose 68\% (solid, filled) and 95\% (dashed) of each branch, and open circles mark the solutions in \textbf{a}. \textbf{c,} Photon-weighted Fermi-LAT light curve above 100\,MeV (points, with catalogue uncertainties) and the light curves predicted for the two branches by force-free simulations (lines). For each prediction an amplitude, a constant background and a phase offset are fitted. Lower panels, residuals in units of the catalogue uncertainties; grey bands mark $\pm1$. \textbf{d,} Separation of the two gamma-ray peaks: the Fermi-LAT measurement (point, with its $1\sigma$ range shaded) and the two predictions. The gamma-ray data are not used in the joint inference.}
\label{fig:gamma}
\end{figure}

Within the displaced-dipole model, the joint X-ray and radio inference restricts the magnetic geometry of J0740 to two distinct, tightly constrained configurations (Fig.~\ref{fig:gamma}a,b). Whereas the X-ray-only analysis leaves the field geometry broadly uncertain, adding radio polarization yields $\alpha=81.14^{+0.42}_{-0.44}$ degrees and places the dipole centre $0.26^{+0.05}_{-0.03}\Req$ from the stellar centre, with the displacement components constrained to within approximately $0.04\Req$ in each branch (Extended Data Fig.~\ref{ed:corner}). The branches differ in the sign of $d_y$, the displacement component normal to the plane of the spin and magnetic axes, but also in their displacement along the spin axis, with $d_z/\Req\simeq-0.08$ and $+0.20$, respectively. We label them the $d_y<0$ and $d_y>0$ branches; they produce distinct arrangements of the heated polar caps (Fig.~\ref{fig:gamma}a). The branches carry 67.7\% and 32.3\% of the joint posterior probability, respectively, despite nearly identical maximum likelihoods ($\Delta\ln\mathcal{L}=0.06$; Extended Data Table~\ref{tab:solutions}). 

Although both magnetic branches fit the X-ray pulsations and radio polarization, they make distinct predictions for gamma-ray emission from the outer magnetosphere. While X-ray and radio observations constrain the field within about $0.15R_{\rm LC}$ of the star, gamma-ray pulses are thought to originate in the current sheet near the light cylinder, $R_{\rm LC}=c/\Omega$ \cite{Cerutti2016,PhilippovSpitkovsky2018,Kalapotharakos2018}. We evolved a representative high-likelihood geometry from each branch using three-dimensional, time-dependent force-free simulations\cite{Spitkovsky2006,Chen_2020} and predicted the gamma-ray emission from the current sheet (Methods). The predicted peak separations are 0.464 cycles for $d_y<0$ and 0.482 cycles for $d_y>0$, compared with the observed $0.4622\pm0.0029$ cycles from Fermi-LAT (ref.~\refn{Smith_2023}; Fig.~\ref{fig:gamma}c,d). These separations were predicted without fitting the gamma-ray data. The $d_y<0$ configuration reproduces the observed separation and also provides a better fit to the full gamma-ray light curve (Methods). Neither prediction fully reproduces the narrow observed peaks, whose detailed shapes depend on particle acceleration and radiation processes not captured by our emission prescription.  The independent gamma-ray comparison therefore strongly favors the $d_y<0$ configuration. Conditioning the X-ray--radio posterior on this branch, without applying a gamma-ray likelihood, gives $\Req=11.50^{+0.57}_{-0.53}\km$ and reduces the probability of $\Req>13\km$ from 2.18\% to 0.69\% (Extended Data Fig.~\ref{ed:branch_radius}).

The small radius inferred for this nearly two-solar-mass neutron star places strong constraints on the properties of matter at supranuclear densities. Using J0740 alone and a flexible, causal Gaussian-process model of the equation of state, including radio polarization shifts the inferred central rest-mass density from $2.72^{+1.05}_{-0.82}\rho_{\rm sat}$ to $3.97^{+0.83}_{-0.74}\rho_{\rm sat}$ (central 68\% credible intervals). At $3\rho_{\rm sat}$, the upper 95\% credible pressure limit falls from 362 to 177\,MeV\,fm$^{-3}$, nearly halving this upper credible limit (Extended Data Fig.~\ref{ed:eos}a,c and Extended Data Table~\ref{tab:eos_results}). Although existing neutron-star radius measurements\cite{Kini2026,Stammler2026,Mauviard2025} already constrain much of this pressure range, adding J0740's radio polarization further reduces the probability of $P(3\rho_{\rm sat})>120\,{\rm MeV\,fm^{-3}}$ from 22.4\% to 10.5\% in the combined analysis (Extended Data Fig.~\ref{ed:eos}b,d).

Our results depend on the adopted displaced-dipole field, current-based heating prescription, static radio-polarization model and spin–orbit alignment. 
Extending the joint framework to alternative radio-emission geometries, multipolar magnetic fields and dissipative magnetospheric models \cite{Bilous2019,Kalapotharakos2021,Petri2026Resistive} would allow observations to distinguish competing models of the magnetosphere and their implications for neutron-star structure.
Higher-resolution gamma-ray simulations and absolute phase alignment across wavelengths would provide further independent tests of the inferred field.

Neutron-star interiors and magnetospheres have traditionally been studied as separate problems, although magnetospheric currents may determine the surface emission used to probe the interior. By linking that emission to radio polarization, we turn the magnetic geometry into a constraint on stellar structure, while gamma-ray observations independently test the inferred field far from the surface. The magnetosphere is therefore not merely a source of uncertainty in measuring a neutron star's interior; it becomes part of the measurement itself.

\FloatBarrier

\begingroup\small
\renewcommand{\refname}{References}

\endgroup

\section*{Methods}

\paragraph{Magnetic field and polar-cap heating.}
We model the stellar field as a dipole whose center is displaced from the stellar center and calculate the surface heating from the analytical polar-cap current of force-free magnetospheres\cite{Gralla2017,Lockhart2019,Huang_2026}, as in ref.~\refn{Huang2026j0740}. The spin frequency is fixed at $\nu=346.53199646262276$\,Hz. In a right-handed body frame with the spin along $+z$, the magnetic moment and the displacement at zero rotational phase are
\begin{equation}
\hat{\boldsymbol m}=(\sin\alpha,0,\cos\alpha),\qquad \boldsymbol d=(d_x,d_y,d_z),
\end{equation}
and we sample $\boldsymbol d/R$, where $R\equiv\Req$. On the sphere $|\boldsymbol r|=R$, with $\boldsymbol q=(\boldsymbol r-\boldsymbol d)/R$, $q=|\boldsymbol q|$, $\boldsymbol e_1=(-\cos\alpha,0,\sin\alpha)$ and $\boldsymbol e_2=(0,-1,0)$, the magnetic colatitude, the Euler potentials and the field (derivatives in units of $R$) are
\begin{equation}
\cos\theta'=\frac{\hat{\boldsymbol m}\cdot\boldsymbol q}{q},\qquad \mathcal A=\frac{\sin^2\theta'}{q},\qquad \beta=\operatorname{atan2}(\boldsymbol q\cdot\boldsymbol e_2,\boldsymbol q\cdot\boldsymbol e_1),
\end{equation}
\begin{equation}
\boldsymbol B=\boldsymbol\nabla\mathcal A\times\boldsymbol\nabla\beta=\frac{3\hat{\boldsymbol q}(\hat{\boldsymbol m}\cdot\hat{\boldsymbol q})-\hat{\boldsymbol m}}{q^3}.
\end{equation}
With $u=GM/(Rc^2)$, $f=1-2u$ and $\omega=2\pi\nu R/c$, the heated region is $0<\mathcal A<\mathcal A_{\rm c}$, where $\mathcal A_{\rm c}=a_0\mathcal A_{\rm nom}$ and $\mathcal A_{\rm nom}=\sqrt{3/2}\,\omega(1+0.2\sin^2\alpha)$ is the nominal open-flux boundary of an inclined force-free dipole\cite{Gralla2017}. The sampled factor $a_0$ specifies an effective cutoff of the current-heated footprint relative to that boundary; it accommodates uncertainty in which parts of the nominally open flux contribute detectable surface heating. Inside this region the polar-cap current is
\begin{align}
\chi&=2\arcsin\sqrt{\mathcal A/\mathcal A_{\rm c}},\\
\Lambda&=2\omega\left[s_{\rm cap}\cos\alpha\,J_0(\chi)+\sin\alpha\,J_1(\chi)\cos\beta\right],\\
(J_r,J_\theta,J_\phi)&=\Lambda\,(B_r/\sqrt f,B_\theta,B_\phi),
\end{align}
where $J_0$ and $J_1$ are Bessel functions, $s_{\rm cap}=-1$ for $\cos\theta'\geq0$ and $+1$ otherwise, and $\Lambda=0$ outside the heated region. We define
\begin{equation}
\boldsymbol W=\beta_\phi\boldsymbol\nabla\mathcal A-\mathcal A_\phi\boldsymbol\nabla\beta,\qquad D_r=\bar r^{-2}\partial_{\bar r}(\bar r^2W_r),\qquad D_\perp=\boldsymbol\nabla\cdot\boldsymbol W-D_r,
\end{equation}
where $\bar r=r/R$ and the subscript $\phi$ denotes the azimuthal derivative. The signed charge-density quantity used in the heating criterion, including frame dragging for a moment of inertia $I=0.4MR^2$, is
\begin{equation}
\rho_*=\sqrt f\,(\omega-\omega_Z)\left(D_r+D_\perp/f\right),\qquad \omega_Z=0.8u\,\omega .
\end{equation}
In the centered, aligned, flat-spacetime limit, this definition of $\rho_*$ has the opposite sign from the conventional physical corotation charge density; this sign convention must be retained in the current-direction test. Following ref.~\refn{HuangChen2025}, heating is switched off where both $J^2-\rho_*^2<0$ and $J_r/\rho_*<0$. The surface temperature is
\begin{align}
T_J&=10^6\,{\rm K}\left[|\boldsymbol J|\max(1-\mathcal A/\mathcal A_{\rm c},0)\right]^{1/4},\\
T&=10^{\ell_{\rm floor}}\,{\rm K}+\mathcal H\,10^{\ell_T}C_\pm T_J,\qquad C_+=10^{-\ell_C/2},\quad C_-=10^{\ell_C/2},
\end{align}
where $\mathcal H=1$ in the active heated region and 0 elsewhere, the subscripts $+$ and $-$ denote the north ($\cos\theta'\geq0$) and south magnetic caps, $\ell_C$ sets the ratio $C_-/C_+=10^{\ell_C}$ of their temperature multipliers, and $T_{\rm floor}=10^{\ell_{\rm floor}}$\,K is a uniform temperature floor. The field and current are normalized to a unit dipole moment, so $T_J$ specifies the relative current-heating pattern. The reference scale $10^6$\,K and fitted factor $10^{\ell_T}$ set its thermal normalization. The factor $C_\pm$ permits different heating efficiencies at the two caps.

\paragraph{X-ray pulse profile.}

The X-ray pulse profiles are computed using the GPU-accelerated framework described in ref.~\refn{ZhouHuang2026}. We interpolate the $256\times256$ temperature map onto 19,200 surface elements of an oblate star with
\begin{equation}
R_s(\theta)=R\,[1+o_2\cos^2\theta],\qquad o_2=(-0.788+1.030u)\,\bar\Omega^2,\qquad \bar\Omega=2\pi\nu\sqrt{R^3/(GM)},
\end{equation}
and use the oblate-Schwarzschild approximation\cite{Morsink_2007,Bogdanov2019}, which includes Schwarzschild light bending and time delays, gravitational redshift, and Doppler boosting and aberration, but not frame dragging or the exterior quadrupole. For a surface element with $g_z=[1-2GM/(c^2R_s)]^{1/2}$, $v=2\pi\nu R_s\sin\theta/g_z$, $\gamma=(1-v^2/c^2)^{-1/2}$, $\delta=[\gamma(1-\boldsymbol v\cdot\hat{\boldsymbol k}/c)]^{-1}$, $\mu'=\delta\mu$ and $E'=E/(g_z\delta)$, the contribution to the observed photon spectrum is ${\cal W}I'_{E'}/E$ with
\begin{equation}
{\cal W}=\frac{g_z\delta^3\mu'\gamma\,dS}{D^2}\frac{d\cos a}{d\cos\psi},\qquad dS=R_s^2\left[1+\left(\frac{\partial_\theta R_s}{R_sg_z}\right)^2\right]^{1/2}d\Omega,
\end{equation}
where $\mu$ is the cosine of the emission angle, $a$ the angle between the ray and the radial direction, $\psi$ the angle between the radius vector and the observer and $D$ the distance. $I'_{E'}$ is the intensity of the fully ionized, non-magnetic hydrogen NSX atmosphere\cite{Ho2009} (table \texttt{nsx\_H\_v200804}) at the local surface gravity of the rotating star\cite{AlGendy_2014}; elements cooler than the table contribute no flux, and parameter points outside its temperature or gravity range are rejected. The NICER profile uses 32 phase nodes and the phase-averaged XMM-Newton spectra.

\paragraph{X-ray data and likelihood.}
We use the NICER and XMM-Newton data products analysed in ref.~\refn{Salmi_2024} and released in the associated public archive (ref.~\refn{Salmi2024data}): 1,176,389 NICER counts in channels $30\leq{\rm PI}<150$ (about 0.3--1.5\,keV) and 32 phase bins, and the EPIC-pn, MOS1 and MOS2 spectra in the same band. The interstellar transmission $\exp[-N_{\rm H}\sigma_{\rm ISM}(E)]$ uses the TBabs table of ref.~\refn{Salmi_2024} with the abundances of ref.~\refn{Wilms2000}. The predicted counts are multiplied by $A_{\rm N}$ for NICER and $A_{\rm X}$ for EPIC, and scale as $(D_{\rm ref}/D)^2$ with $D_{\rm ref}=1.14$\,kpc. For instrument $X$, channel $j$ and phase bin $p$, with predicted source counts $s_{Xjp}$ and a phase-independent background rate $b_{Xj}$,
\begin{equation}
{\cal L}_X\propto\prod_j\int_{b^-_{Xj}}^{b^+_{Xj}}db_{Xj}\prod_p\operatorname{Pois}\!\left(n_{Xjp}\,\middle|\,s_{Xjp}+\frac{t_Xb_{Xj}}{N_{\phi,X}}\right),
\end{equation}
with $N_{\phi,X}=32$ for NICER and 1 for EPIC. The background rates have flat priors and are marginalized numerically, over $[0,\infty)$ for NICER and, for EPIC, between $(n_{Bj}\mp4\sqrt{n_{Bj}})/(t_B\,\mathrm{BACKSCAL})$, where $n_{Bj}$ are blank-sky counts with exposure $t_B$ and the lower bound is set to zero if negative.

\paragraph{Radio polarization data and likelihood.}
The radio data are the calibrated, frequency-averaged 1,500-MHz Green Bank Telescope profile of the NANOGrav polarimetry release associated with ref.~\refn{Wahl_2022}, with Faraday rotation (${\rm RM}=-37.82$\,rad\,m$^{-2}$) removed. We form $Q$ and $U$ with the archived feed and calibration conventions, measure the PA as $\psi_{\rm obs}=\tfrac12\operatorname{atan2}(U,Q)$, increasing from north through east\cite{van_Straten_2010}, and subtract off-pulse means. With noise $\sigma_n^2=(\sigma_Q^2+\sigma_U^2)/2$, we fit the 312 of 2,048 phase bins in which the total intensity is detected at $\geq3\sigma$ and the debiased linear polarization $L_i=[\max(Q_i^2+U_i^2-\sigma_n^2,0)]^{1/2}$ satisfies $L_i/\sigma_n\geq3$; this mask is fixed before the inference.

We calculate the PA with the vector form of the displaced-dipole rotating-vector model\cite{P_tri_2016}. At observed radio phase $\varphi$,
\begin{align}
\Phi&=2\pi(\varphi-\phi_0+\delta\phi_{\rm R}),\qquad \hat{\boldsymbol m}(\Phi)={\cal R}_z(\Phi)\,\hat{\boldsymbol m},\qquad \boldsymbol d(\Phi)={\cal R}_z(\Phi)\,\boldsymbol d,\\
\boldsymbol n&=(\sin\zeta,0,\cos\zeta),\qquad \boldsymbol w=(-\cos\zeta,0,\sin\zeta),\qquad \boldsymbol r_{\rm e}=(R+h)\,\boldsymbol n,\\
\boldsymbol n_\Pi&=\hat{\boldsymbol m}(\Phi)\times\left[\boldsymbol d(\Phi)-\boldsymbol r_{\rm e}\right],\qquad \boldsymbol n_p=\boldsymbol n_\Pi\times\boldsymbol n,\\
\psi_{\rm vec}&=\operatorname{atan2}\left[(\boldsymbol w\times\boldsymbol n_p)\cdot\boldsymbol n,\ \boldsymbol w\cdot\boldsymbol n_p\right],
\end{align}
and the model PA is $\psi_0+\psi_{\rm vec}$. Here ${\cal R}_z$ is a right-handed rotation about the spin axis, $\boldsymbol n$ points to the observer, $\boldsymbol r_{\rm e}$ is the emission point at height $h$ on the radial line towards the observer, $\boldsymbol n_p$ is the sky-plane polarization direction, and $\psi_{\rm vec}$ is the negative of the angle in equation~11 of ref.~\refn{P_tri_2016}. This geometric construction uses the magnetic-meridian plane defined by the displaced dipole and the assumed emission point. $h$ is an effective PA emission height. The radio and NICER data have no common absolute phase reference, so the radio phase offset $\delta\phi_{\rm R}$ is free. For each fitted bin we rotate $Q$ and $U$ into components parallel and perpendicular to the model angle $\psi_i$,
\begin{equation}
r_{\parallel i}=Q_i\cos2\psi_i+U_i\sin2\psi_i,\qquad r_{\perp i}=-Q_i\sin2\psi_i+U_i\cos2\psi_i,\qquad S_i^2=\sigma_n^2+(2L_i\sigma_{\rm sys})^2,
\end{equation}
and use
\begin{equation}
\ell_i(\psi_i)=-\frac{r_{\perp i}^2}{2S_i^2}-\frac12\ln(2\pi S_i^2)+\ln\left[(1-f_{\rm OPM})\,\Phi_{\rm N}\!\left(\frac{r_{\parallel i}}{\sigma_n}\right)+f_{\rm OPM}\,\Phi_{\rm N}\!\left(-\frac{r_{\parallel i}}{\sigma_n}\right)\right],
\end{equation}
where $\Phi_{\rm N}$ is the standard-normal cumulative distribution. Equation (18) requires $\sigma_{\rm sys}$ in radians, whereas its prior and posterior are reported in degrees. The last term follows from marginalizing a non-negative linear-polarization amplitude with a flat prior. $f_{\rm OPM}$ is the probability of the orthogonal mode, and $\sigma_{\rm sys}$ represents intrinsic PA fluctuations. The Shapiro delay does not fix the sense of the orbital inclination, so the two global PA senses receive equal weight,
\begin{equation}
\ell_{\rm R}=\ln\left\{\tfrac12\exp\Big[\sum_i\ell_i(\psi_0+\psi_{\rm vec})\Big]+\tfrac12\exp\Big[\sum_i\ell_i(\psi_0-\psi_{\rm vec})\Big]\right\},
\end{equation}
The joint log-likelihood is the sum of the four X-ray terms and $\ell_{\rm R}$; the X-ray-only inference uses the X-ray terms.

\paragraph{Priors, sampling and posterior summaries.}
The joint inference samples 21 parameters and the X-ray-only inference the 16 X-ray parameters, with identical priors on all shared parameters (Extended Data Table~\ref{tab:priors}). The displacement is uniform in volume within $|\boldsymbol d|/R\leq0.95$, and $R_{\rm LC}=c/(2\pi\nu)=137.7$\,km. The mass prior is the Shapiro-delay measurement, ${\cal N}(2.082,0.0703^2)\,\Msun$ truncated to $[1.6,2.4]\,\Msun$ (ref.~\refn{Fonseca_2021}). Assuming spin--orbit alignment, we apply the timing inclination to $\zeta$ through a Gaussian in $c_\zeta=\cos\zeta$ conditioned on the mass and truncated to $[0,1]$,
\begin{equation}
\mu_c(M)=0.0427+\frac{0.0131^2}{0.0703^2}\left(\frac{M}{\Msun}-2.082\right),\qquad \sigma_c^2=0.00304^2-\frac{0.0131^4}{0.0703^2},
\end{equation}
which corresponds to a bivariate Gaussian with means $(2.082,0.0427)$, variances $0.0703^2$ and $0.00304^2$ and covariance $0.0131^2$ for $(M/\Msun,\cos\zeta)$. The priors on the distance, the column density and the correlated effective-area factors follow ref.~\refn{Salmi_2024}. We sample posteriors by nested sampling\cite{Skilling2006} with UltraNest 4.5.2 (ref.~\refn{buchner2021}) and 6,000 initial live points. With bootstrap realizations of the nested-sampling weights we require Monte Carlo errors below 0.05 posterior standard deviations for the 2.5th to 97.5th percentiles of every parameter (0.02\,km for the central radius quantiles) and below 0.02 for the branch probabilities. The effective sample sizes are 64,370 (joint) and 23,722 (X-ray only). We quote medians with central 68\% (and, where stated, 95\%) credible intervals; contours enclose the stated probability of a weighted Gaussian kernel density estimate, and branch probabilities are sums of normalized weights with $d_y<0$ and $d_y\geq0$.

\paragraph{Origin of the radius constraint.}
Radio polarization does not measure the stellar radius directly, it restricts the transverse orientation of the displaced magnetic dipole, while that same displacement controls the heated polar-cap geometry needed to reproduce the X-ray pulsations.  At the reference rotational phase we decompose the displacement as $\boldsymbol d=d_\parallel\hat{\boldsymbol m}+d_\theta\boldsymbol e_\theta+d_y\boldsymbol e_y$, with $\boldsymbol e_\theta=(\cos\alpha,0,-\sin\alpha)$, $\boldsymbol e_y=(0,1,0)$, $d_\parallel=\sin\alpha\,d_x+\cos\alpha\,d_z$ and $d_\theta=\cos\alpha\,d_x-\sin\alpha\,d_z$. The general phase dependence follows the rotations in equation~(14). Because $d_\parallel$ cancels in the cross product,
\begin{equation}
\boldsymbol n_\Pi=\hat{\boldsymbol m}\times\left[d_\theta\boldsymbol e_\theta+d_y\boldsymbol e_y-(R+h)\,\boldsymbol n\right],
\end{equation}
and because the magnitude of $\boldsymbol n_\Pi$ does not affect the PA, the displacement of the dipole center enters only through
\begin{equation}
b_\theta=\frac{d_\theta}{R+h},\qquad b_y=\frac{d_y}{R+h}.
\label{eq:b}
\end{equation}
The PA depends on the orientation, not the magnitude, of $\boldsymbol n_\Pi$, and hence on the transverse displacement only through $b_\theta$ and $b_y$. Scaling $R$, $h$ and $\boldsymbol d$ together leaves the modeled PA unchanged: radio polarization alone does not provide an absolute length scale. Changing $h$ rescales both transverse components by the same factor and leaves their ratio $d_\theta/d_y$ unchanged at fixed $\alpha$ and $\zeta$. The overall scale remains correlated with $h$ and $R$ in the joint posterior (Extended Data Fig.~\ref{ed:corner}). The X-ray calculation uses the same displacement to set the hotspot configuration (Fig.~\ref{fig:gamma}a). At the radio-favored inclination, large-radius X-ray-only solutions require much larger $|d_\theta/d_y|$ than the joint posterior permits (Extended Data Fig.~\ref{ed:information}d). This mismatch in the required displacement orientation produces the suppression of the large-radius tail.

The X-ray displacement--radius correlation has a simple geometric interpretation. For the nearly orthogonal magnetic geometry favored here, $\boldsymbol e_\theta$ points approximately along $-z$, so $d_\theta$ mainly changes the latitudes of the polar caps. Define $D_\theta=d_\theta/R$ and $D_y=d_y/R$. On a spherical reference surface, the intersections of the displaced dipole axis have
\[
\frac{z_\pm}{R}=-D_\theta\sin\alpha
\pm\cos\alpha\sqrt{1-D_\theta^2-D_y^2}.
\]
In the limit $\alpha=90^\circ$, both lie at latitude $-\arcsin D_\theta$. Increasing $|D_\theta|$ then moves them away from the equator and reduces the rotational variation of their projected areas by the factor $\sqrt{1-D_\theta^2}$ for an equatorial observer.

Light bending supplies the competing radius dependence. For illustration, a small isotropically emitting spot that remains visible throughout a rotation has, in this orthogonal limit with $\zeta=90^\circ$, the approximate pulsed fraction
\[
\frac{F_{\max}-F_{\min}}{F_{\max}+F_{\min}}
\simeq\frac{1-2u}{2u}\sqrt{1-D_\theta^2},
\qquad u=\frac{GM}{Rc^2},
\]
using the approximate Schwarzschild bending relation of ref.~\refn{Beloborodov2002}, applicable at $R\gtrsim4GM/c^2$. At fixed mass, increasing $R$ increases the first factor, whereas increasing $|D_\theta|$ decreases the second. A larger meridional displacement can therefore compensate for weaker light bending. This limiting argument motivates the trend.

Let $\boldsymbol\theta$ be the shared parameters, $\boldsymbol\eta$ the five radio parameters, and $p_0=p(\boldsymbol\theta\,|\,X,T)$ and $p_1=p(\boldsymbol\theta,\boldsymbol\eta\,|\,X,P,T)$ the two posteriors, where $T$, $X$ and $P$ denote the timing, X-ray and PA data. Then $p_1\propto p_0\,\pi(\boldsymbol\eta)\,{\cal L}_{\rm PA}(\boldsymbol\theta,\boldsymbol\eta)$, and for the region $H=\{R>14\km\}$ and its complement $\bar H$ the change in posterior odds is
\begin{equation}
\frac{P_1(H)/P_1(\bar H)}{P_0(H)/P_0(\bar H)}=\frac{\langle{\cal L}_{\rm PA}\rangle_{X,T,H}}{\langle{\cal L}_{\rm PA}\rangle_{X,T,\bar H}}\simeq0.00477,
\end{equation}
where the angled brackets denote expectations over the X-ray--timing posterior restricted to the stated radius region, with the radio likelihood first marginalized over its nuisance-parameter prior $\pi(\boldsymbol\eta)$. This corresponds to a 210-fold reduction (183--250 over bootstrap realizations of the nested-sampling weights). Reweighting the X-ray-only samples so that their $\alpha$ marginal matches the joint posterior while keeping all conditional correlations, $q(\boldsymbol\theta)=p_0(\boldsymbol\theta\,|\,\alpha)\,p_1(\alpha)$, gives $P(R>14\km)=18.7\%$, compared with 17.7\%; halving or doubling the density bandwidths changes this by less than 0.05 percentage points (Extended Data Fig.~\ref{ed:information}c). Within the joint 95\% interval $80.23^\circ<\alpha<81.95^\circ$, X-ray-only samples with $R>14\km$ have median $|d_\theta/d_y|$ of 4.77 ($d_y<0$) and 4.15 ($d_y>0$), whereas the joint posterior gives 0.41 and 1.01 (Extended Data Fig.~\ref{ed:information}d).

We also maximized the PA likelihood over the five radio parameters at 126 fixed X-ray-only geometries: 16 weighted draws and the highest-likelihood sample of each $d_y$ sign in each of seven radius intervals. The highest-likelihood geometry between 14 and 15\,km is the 14.1-km solution of Fig.~\ref{fig:radius}. Relative to the best X-ray-only sample in the same 1-km interval, the best joint sample loses 3.74 in X-ray log-likelihood at 14--15\,km and 19.55 at 16--17\,km (Extended Data Fig.~\ref{ed:information}e).

\paragraph{Predictions of individual solutions.}
We evaluated the solutions of Fig.~\ref{fig:radius} with a CPU build of the production likelihood code, which reproduces the stored log-likelihood of the best joint sample to $2\times10^{-9}$. The 11.55-km joint solution, the 14.09-km X-ray-only solution and the 16.26-km joint sample have X-ray log-likelihoods of $-21861.34$, $-21861.45$ and $-21881.18$, NICER profile $\chi^2$ values of 27.0, 26.4 and 39.8 for 32 phase bins, and optimized PA log-likelihoods of $-205.56$, $-395.63$ and $-208.85$. The 14.09-km profile differs from the 11.55-km profile by at most $0.32\sigma$ in any bin.

\paragraph{Robustness of the polarization constraint.}
At fixed X-ray parameters we re-optimized the radio parameters under five modifications of the radio likelihood: (i) separate emission heights for the main pulse (radio phases below 0.42) and the interpulse; (ii) separate heights and radio phase offsets for the two pulses; (iii) equal mode probabilities, $f_{\rm OPM}=1/2$; (iv) perpendicular residuals correlated as a first-order autoregressive process along the fitted bins, with correlation $\rho^{\Delta}$ between bins $\Delta$ apart and $\rho=0.70$, the adjacent-bin correlation of the residuals of the joint solution; and (v) modifications (ii)--(iv) together. Each optimization combines 12,000 random starts, Nelder--Mead refinement and random restarts.  For the 14.09-km X-ray-only geometry, the optimized PA log-likelihood deficit relative to the best joint solution decreases from 190.1 under the adopted likelihood to 9.2 when the tested modifications are combined. These fixed-geometry comparisons illustrate the sensitivity of individual solutions to the radio-likelihood assumptions. We assess the posterior-level robustness separately by reweighting the radius posterior under alternative radio likelihoods (Extended Data Fig.~\ref{ed:robustness}b). For the adopted likelihood, Extended Data Fig.~\ref{ed:robustness}a shows how the 14.09-km solution's PA deficit accumulates across the fitted radio bins.

Our code implements first-order aberration and retardation\cite{Blaskiewicz1991,HibschmanArons2001} and near-zone sweepback\cite{DyksHarding2004} as shifts of the rotation angle by $3\rho_{\rm e}-\delta_t$ and $\rho_{\rm e}\sin\zeta$, where $\rho_{\rm e}=(R+h)/R_{\rm LC}$ and $\delta_t$ is the light-travel advance relative to the surface. With one emission height these shifts are common to all bins and are absorbed exactly by $\delta\phi_{\rm R}$, whose prior is uniform over a full rotation. Separate heights give different shifts, which we test below. Effects beyond first order in $\rho_{\rm e}$ (ref.~\refn{CraigRomani2012}) and propagation through the magnetospheric plasma\cite{WangLaiHan2010} may also change the shape of the PA swing; we do not model them.

\paragraph{Radius posterior under alternative radio likelihoods.}
Because $p_1\propto p_0\,\pi(\boldsymbol\eta)\,{\cal L}_{\rm PA}$, the posterior of the shared parameters under another radio likelihood ${\cal L}'$ with the same radio prior is $p'(\boldsymbol\theta)\propto p_0(\boldsymbol\theta)\,Z'(\boldsymbol\theta)$, where $Z'(\boldsymbol\theta)=\int\pi(\boldsymbol\eta)\,{\cal L}'(\boldsymbol\theta,\boldsymbol\eta)\,d\boldsymbol\eta$. We therefore reweight $n_0=4{,}000$ equally weighted X-ray-only samples and $n_1=3{,}000$ joint samples instead of repeating the nested sampling. For each sample we maximize ${\cal L}'$ with the Nelder--Mead algorithm, starting from the best of 120 random points, from a library of 46 radio solutions taken from the joint posterior and from large-radius fits and from their own radio parameters for joint samples. For 240 joint samples started without their own parameters, the optimum was never below the likelihood of the sampled parameters. We evaluate $Z'$ in the Laplace approximation\cite{TierneyKadane1986}, in the coordinates in which the radio prior is uniform; for the 3--19\% of X-ray-only samples whose optimum lies on a prior bound, we add the median Laplace correction of the joint samples to the maximum log-likelihood. The joint samples follow $p_0Z/c$, with $Z$ the marginal radio likelihood of the production model and $c=\int p_0Z\,d\boldsymbol\theta$, so the pooled samples receive weights $w\propto Z'/(n_0+n_1Z/c)$, with $c$ determined self-consistently\cite{Kong2003}.

With the production likelihood this gives $\Req=11.58^{+0.66}_{-0.57}$\,km, $P(\Req>14\km)=0.07\%$ and $\alpha=81.15^{+0.42}_{-0.46}$ degrees, compared with $11.59^{+0.64}_{-0.57}$\,km, 0.10\% and $81.14^{+0.42}_{-0.44}$ degrees from nested sampling. With correlated residuals it gives $\Req=11.66^{+0.64}_{-0.54}$\,km, $P(\Req>13\km)=4.1\%$, $P(\Req>14\km)=0.9\%$ and $\alpha=80.86^{+0.85}_{-0.87}$ degrees. With separate heights for the two pulses, each with the aberration and retardation shift of its own height, it gives $\Req=11.64^{+0.42}_{-0.56}$\,km, $P(\Req>13\km)=0.3\%$, $P(\Req>14\km)=0.004\%$ and $\alpha=80.97^{+0.81}_{-1.50}$ degrees. When separate heights are combined with correlated residuals, the highest PA likelihoods occur for two X-ray-only samples ($\alpha=84.5^\circ$ and $87.9^\circ$) with the main-pulse height at its upper bound, $0.3R_{\rm LC}$, the interpulse height at its lower bound and no orthogonal-mode emission, where the first-order treatment of aberration and retardation is not adequate. Because these two samples dominate the weights, we do not quote a posterior; the best joint log-likelihood in each 1-km interval between 14 and 17\,km is lower than the overall best by 9.2 to 10.9.

\paragraph{Force-free simulations and gamma-ray light curves.}
For each branch we take a representative high-likelihood geometry of the joint inference, with $\alpha$, $\zeta$, $\boldsymbol d/R$ and $R$ inside the central 95\% credible intervals of that branch, as the stellar field of a global, three-dimensional, time-dependent force-free simulation with CoffeeGPU\cite{Chen_2020}. These are branch-representative simulation inputs; Fig.~\ref{fig:gamma}a and Extended Data Table~\ref{tab:solutions} separately show the highest-likelihood surface examples. The exact simulated values of $\alpha$, $\zeta$, $\boldsymbol d/R$ and $R/R_{\rm LC}$, together with the run configurations, will accompany the released gamma-ray templates. The simulations solve
\begin{gather}
\partial_t\boldsymbol B=-\boldsymbol\nabla\times\boldsymbol E,\qquad \partial_t\boldsymbol E=\boldsymbol\nabla\times\boldsymbol B-\boldsymbol J,\\
\boldsymbol J=\frac{(\boldsymbol\nabla\cdot\boldsymbol E)\,\boldsymbol E\times\boldsymbol B}{B^2}+\frac{\boldsymbol B\cdot(\boldsymbol\nabla\times\boldsymbol B)-\boldsymbol E\cdot(\boldsymbol\nabla\times\boldsymbol E)}{B^2}\,\boldsymbol B,
\end{gather}
in units with $c=1$ on a $768^3$ Cartesian grid, with the rotating displaced dipole on a conducting stellar boundary at the simulated $R/R_{\rm LC}$. The numerical scheme, which enforces $\boldsymbol E\cdot\boldsymbol B=0$ and $E^2\leq B^2$, is that of ref.~\refn{Chen_2020}. The gamma-ray emissivity of the current sheet is
\begin{equation}
\lambda_{\rm sh}=\frac{\boldsymbol B\cdot\boldsymbol\nabla\times\left[\boldsymbol B+\boldsymbol\beta_c\times(\boldsymbol\beta_c\times\boldsymbol B)\right]}{B^2},\qquad j_\gamma\propto|\lambda_{\rm sh}|B^2,\qquad \boldsymbol\beta_c=\boldsymbol\Omega\times\boldsymbol r/c,
\end{equation}
restricted to $0.5<r/R_{\rm LC}<1.5$ and $|\lambda_{\rm sh}|R_{\rm LC}>5$ (ref.~\refn{Chen_2020}). Photons are emitted along $\boldsymbol e=\boldsymbol v_D\pm(1-v_D^2)^{1/2}\hat{\boldsymbol B}$, with $\boldsymbol v_D=\boldsymbol E\times\boldsymbol B/B^2$ and a Gaussian angular spread of 0.02\,rad, and their observed phase,
\begin{equation}
\varphi_\gamma=\frac{\Omega t-\operatorname{atan2}(e_y,e_x)-\boldsymbol e\cdot\boldsymbol r/R_{\rm LC}}{2\pi}\pmod 1,
\end{equation}
includes the light-travel time. Light curves combine 32 snapshots per rotation and 16 directions within the emission cone for observers within $0.5^\circ$ of the inferred viewing angle. We average rotations 9 and 10, the latest interval reached by both simulations, and locate each peak as the maximum of the light curve smoothed on a 0.005-cycle scale, refined by a parabolic fit. 

We compare the templates with the photon-weighted Fermi-LAT\cite{Atwood2009} light curve above 100\,MeV from the Third Fermi-LAT Pulsar Catalog\cite{Smith_2023}, using its 100 phase bins and uncertainties. For each template we fit a non-negative amplitude, a non-negative constant background and a phase offset, which do not change the peak separation. The predicted separations are 0.4641 ($d_y<0$) and 0.4817 cycles ($d_y>0$), compared with $0.4622\pm0.0029$ cycles, and the fits give $\chi^2=144.4$ and 200.7. In nine single-parameter variations of the emissivity prescription (inner and outer radius of the emitting region, current threshold, radial weighting and beam width), applied to earlier simulation intervals, the $d_y<0$ template always gives the lower $\chi^2$, by 8 to 58. Using 64 instead of 16 directions in the emission cone changes the separations by at most $2.1\times10^{-4}$ cycles. Because the prescription does not model particle acceleration, radiative transfer or the gamma-ray luminosity, we only use the peak separation as a robust test of the geometry and do not include the gamma rays in the likelihood.

\paragraph{Dense-matter Application}
We sample a Gaussian process for $y=\log[s/(1-s)]$, where $s=dP/d\epsilon$ is the squared sound speed in units of $c^2$ and $\epsilon$ is energy density. The transformed process enforces $0<s<1$\cite{LandryEssick2019}. We match the process to the SLy fit\cite{Read2009,DouchinHaensel2001} at $\rho_{\rm sat}=2.7\times10^{14}$\,g\,cm$^{-3}$ in rest-mass density. With $x=\ln(\epsilon/\epsilon_{\rm sat})$, the mean is $y_0+(y_\infty-y_0)(1-e^{-x/x_s})$, with $\mathrm{logit}^{-1}(y_\infty)$ uniform on $[0.27,0.76]$ and $x_s$ uniform on $[0.20,0.80]$. We use a Mat\'ern-$3/2$ covariance conditioned on zero fluctuation at $x=0$, with independent, equally weighted choices of amplitude $\{1.3,2.0,2.7\}$ and correlation length $\{0.30,0.55,0.90\}$. We obtain $P$ by integrating $s\,d\epsilon$ and $\rho$ from $d\ln\rho=d\epsilon/(\epsilon+P)$.

We solve the Tolman--Oppenheimer--Volkoff equations\cite{Tolman1939,OppenheimerVolkoff1939} in pseudo-enthalpy\cite{Lindblom1992} and refine the first mass maximum. The baseline analysis retains 28,403 of 32,768 draws with a single resolved stable branch reaching $1\,\Msun$. This prior permits rapid changes in stiffness and restricts the analysis to continuous equations of state with one stable branch. We use the spin corrections of ref.~\refn{KonstantinouMorsink2022} to predict each pulsar's observed mass and equatorial radius along the sequence of fixed central density, and report EOS radii at zero spin. For the SLy fit the solver gives $M_{\rm max}=2.047\,\Msun$ and $R_{1.4}=11.706$\,km. Among 1,760 matched draws, doubling the central-density sampling and nearly doubling the integration steps changes $R_{2.0}$ by less than 0.002\,km for 95\% of draws supporting this mass at both resolutions.

The baseline uses the released joint mass--radius chains for J0030 (Kini et al., PDT-U, NICER and XMM-Newton), J0437 (Stammler et al., multi-wavelength headline fit) and J0614 (Mauviard et al., ST+PDT, NICER and XMM-Newton). We estimate each joint density $\widehat p_i(M,R)$ with a weighted two-dimensional Gaussian kernel, retaining its mass--radius covariance and enforcing the published sampling support. We treat the radio-timing mass densities used in the original pulse-profile analyses as observational factors $T_i(M)$. Specifically, if $\pi_i^{\rm samp}=\pi_i^{\rm geom}T_i$, we use the EOS likelihood
\[
{\cal L}_i(E)=\int_{1\,\Msun}^{\min[3\,\Msun,M_{\rm max}^{\rm rot}(E,\nu_i)]}
\frac{\widehat p_i(M,R_{\rm eq}(M;E,\nu_i))}
{\pi_i^{\rm samp}(M,R_{\rm eq}(M;E,\nu_i))}
T_i(M)\,\frac{dM}{2\,\Msun}.
\]
The geometric priors $\pi_i^{\rm geom}$ are constant inside the adopted support. The timing factors therefore cancel algebraically with those implicit in the chain priors and each timing mass enters once. For the timing-only J0740 case we integrate its truncated Shapiro-delay mass density over the same allowed masses. We multiply the independent pulsar likelihoods to weight each EOS draw. The adopted stellar-mass measure is uniform on the common interval $[1,3]\,\Msun$, with zero likelihood above each EOS's rotating mass limit. We use the same mass measure in all three J0740 comparisons.

Extended Data Fig.~\ref{ed:eos} and Extended Data Table~\ref{tab:eos_results} show three inferences with the same EOS prior and J0740 timing information. We successively include its X-rays and its PA, first using J0740 alone and then combining it with J0030, J0437 and J0614. The combined inference treats the pulsar likelihoods as independent, conditional on the adopted pulse-profile models. To estimate the density reached inside J0740, we compute the conditional mass posterior along each rotating sequence using the corresponding J0740 likelihood, map that mass to central rest-mass density at fixed EOS and marginalize over the EOS posterior.

\paragraph{Data availability.}
The NICER and XMM-Newton data were analysed in ref.~\refn{Salmi_2024} and released in the associated public archive (ref.~\refn{Salmi2024data}); the polarization profile is from the NANOGrav release associated with ref.~\refn{Wahl_2022}, and the Fermi-LAT light curve is from ref.~\refn{Smith_2023}. The complete weighted posteriors from the joint X-ray and radio-polarization fit and the matched X-ray-only fit are publicly available on Zenodo at \url{https://doi.org/10.5281/zenodo.24484923}. The record includes a standalone mass--radius sample table for the joint fit and the source data for all figures, including the radio reweighting products, gamma-ray templates and derived equation-of-state quantities and weights.

\paragraph{Code availability.}
UltraNest is publicly available\cite{buchner2021}, and CoffeeGPU is described in ref.~\refn{Chen_2020}. The likelihood implementation and scripts for radio-likelihood reweighting, equation-of-state calculations, gamma-ray template analysis and figure generation are deposited in the private repository \url{https://github.com/ChunHuangPhy/J0740-multiwavelength}. The package includes the calibrated inputs and instrument responses, implemented prior definitions, surface-grid treatment, EOS Gaussian-process and kernel-density settings, and exact force-free simulation inputs and template-extraction settings. Reproduction instructions and numerical validation reports are provided. The repository will be made public upon journal publication and is available to referees on request.
\begingroup\small
\renewcommand{\refname}{Methods references}

\endgroup

\paragraph{Acknowledgements.}
This work uses data products released by the NICER, XMM-Newton, NANOGrav and Fermi-LAT collaborations. The author thanks Zenodo for providing public access to the posterior samples and figure source data. The computations were performed on graphics processing units of the Department of Physics, Washington University in St. Louis. C.H. acknowledges support from NSF
grant AST-2308111 and NASA grant 80NSSC26K0936. The author thanks Mark Alford and Alexander Chen for insightful discussions. 

The author used generative artificial-intelligence
tools, including OpenAI Codex and Anthropic Claude,
to assist with numerical cross-checks, code development,
and language editing during the analysis and preparation of this manuscript. All scientific results, interpretations, and final manuscript content were independently
reviewed and verified by the author.

\paragraph{Author contributions.}
C.H. designed the study, developed the joint inference and the simulations, analysed the data and wrote the paper.

\paragraph{Competing interests.}
The author declares no competing interests.

\paragraph{Additional information.}
Correspondence and requests for materials should be addressed to Chun Huang.

\clearpage
\section*{Extended Data}
\renewcommand{\figurename}{Extended Data Fig.}
\renewcommand{\tablename}{Extended Data Table}
\setcounter{figure}{0}
\setcounter{table}{0}

\begin{table}[!htbp]
\centering
\caption{\textbf{Priors and posteriors.} Posterior values are medians with central 68\% credible intervals. For the displacement components and $\phi_0$, values are given separately for the $d_y<0$ / $d_y>0$ branches, which carry posterior probabilities of 39.1\%/60.9\% in the X-ray-only inference and 67.7\%/32.3\% in the joint inference. $\ell_T$ and $\ell_C$ set the temperature scale and the north--south temperature ratio of the caps, $a_0$ scales the heated open flux, $\phi_0$ is the X-ray phase of the reference meridian, $h$ is the radio emission height, $\psi_0$, $\delta\phi_{\rm R}$, $\sigma_{\rm sys}$ and $f_{\rm OPM}$ are the PA zero point, radio phase offset, intrinsic PA scatter and orthogonal-mode probability, and $A_{\rm N}$ and $A_{\rm X}$ are the NICER and XMM-Newton effective-area factors. $^{\rm a}$Gaussian in $\cos\zeta$ conditioned on $M$, from the Shapiro delay assuming spin--orbit alignment (Methods). $^{\rm b}$Shape 1.7, location 1.002\,kpc and scale 0.227\,kpc, on 0.01--1.7\,kpc. $^{\rm c}$Correlation coefficient 0.916; each factor truncated at five standard deviations.}
\label{tab:priors}
\footnotesize
\renewcommand{\arraystretch}{1.25}
\begin{tabular}{llll}
\toprule
Parameter & Prior & X-ray only & X-ray + radio PA\\
\midrule
$d_x/R_{\rm eq}$ & uniform in volume, & $0.087^{+0.088}_{-0.081}$ / $-0.089^{+0.082}_{-0.081}$ & $0.072^{+0.038}_{-0.037}$ / $-0.090^{+0.037}_{-0.038}$ \\
$d_y/R_{\rm eq}$ & $|\boldsymbol d|/R_{\rm eq}\le0.95$ & $-0.194^{+0.028}_{-0.026}$ / $0.194^{+0.027}_{-0.029}$ & $-0.216\pm0.021$ / $0.214\pm0.022$ \\
$d_z/R_{\rm eq}$ &  & $-0.091^{+0.266}_{-0.367}$ / $0.075^{+0.303}_{-0.266}$ & $-0.079^{+0.015}_{-0.016}$ / $0.203^{+0.026}_{-0.025}$ \\
$M$ ($M_\odot$) & $\mathcal N(2.082,0.0703^2)$ on $[1.6,2.4]$ & $2.07\pm0.07$ & $2.07\pm0.07$ \\
$R_{\rm eq}$ (km) & $U(6,20)$ & $12.55^{+1.59}_{-0.93}$ & $11.59^{+0.64}_{-0.57}$ \\
$\alpha$ (deg) & $\cos\alpha\sim U(0,1)$ & $70^{+13}_{-16}$ & $81.14^{+0.42}_{-0.44}$ \\
$\zeta$ (deg) & Shapiro delay$^{\rm a}$ & $87.58^{+0.18}_{-0.17}$ & $87.58^{+0.18}_{-0.17}$ \\
$\ell_{\rm floor}$ & $U(2,4.5)$ & $3.17^{+0.90}_{-0.83}$ & $3.25^{+0.85}_{-0.84}$ \\
$\ell_T$ & $U(-2,2)$ & $0.193^{+0.056}_{-0.062}$ & $0.257^{+0.036}_{-0.043}$ \\
$\ell_C$ & $U(-0.7,1.7)$ & $0.0012^{+0.0127}_{-0.0104}$ & $0.0008\pm0.0052$ \\
$a_0$ & $U(0.1,1.5)$ & $0.29^{+0.28}_{-0.12}$ & $0.24^{+0.21}_{-0.09}$ \\
$\phi_0$ (cycles) & $U(0,1)$ & $0.284^{+0.008}_{-0.009}$ / $0.783\pm0.008$ & $0.291\pm0.007$ / $0.788^{+0.008}_{-0.007}$ \\
$h/R_{\rm LC}$ & log-uniform $[0.005,0.3]$ & -- & $0.044^{+0.016}_{-0.014}$ \\
$\psi_0$ (deg) & $U(0,180)$ & -- & $125.72\pm0.66$ \\
$\delta\phi_{\rm R}$ (cycles) & $U(-0.5,0.5)$ & -- & $0.122^{+0.008}_{-0.007}$ \\
$\sigma_{\rm sys}$ (deg) & log-uniform $[0.1,30]$ & -- & $5.95^{+0.42}_{-0.39}$ \\
$f_{\rm OPM}$ & $U(0,0.5)$ & -- & $0.064^{+0.015}_{-0.013}$ \\
$N_{\rm H}$ ($10^{20}$ cm$^{-2}$) & $U(0,10)$ & $1.39^{+1.60}_{-0.97}$ & $1.38^{+1.60}_{-0.97}$ \\
$D$ (kpc) & skew normal$^{\rm b}$ & $1.21^{+0.18}_{-0.16}$ & $1.20^{+0.17}_{-0.15}$ \\
$A_{\rm N}$ & $\mathcal N(1,0.104^2)$$^{\rm c}$ & $1.00\pm0.10$ & $0.99\pm0.10$ \\
$A_{\rm X}$ & correlated with $A_{\rm N}$$^{\rm c}$ & $0.99^{+0.10}_{-0.11}$ & $0.99^{+0.10}_{-0.11}$ \\
$GM/(R_{\rm eq}c^2)$ & derived & $0.244^{+0.018}_{-0.027}$ & $0.264^{+0.011}_{-0.012}$ \\
$|\boldsymbol d|/R_{\rm eq}$ & derived & $0.31^{+0.23}_{-0.09}$ & $0.26^{+0.05}_{-0.03}$ \\
$h$ (km) & derived & -- & $6.1^{+2.2}_{-2.0}$ \\
\bottomrule
\end{tabular}
\end{table}

\begin{table}[!htbp]
\centering
\caption{\textbf{Highest-likelihood solutions of the two branches.} Parameter values of the solutions shown in Fig.~\ref{fig:gamma}a, and the properties of their heated caps. Cap latitudes and longitudes are heating-weighted centroids in the body frame, and $r_{99.9}$ is the projected radius that contains 99.9\% of the $(T^4-T_{\rm floor}^4)$-weighted area of the cap. The latitude of the observer is $90^\circ-\zeta$.}
\label{tab:solutions}
\small
\renewcommand{\arraystretch}{1.2}
\begin{tabular}{lcc}
\toprule
 & $d_y<0$ branch & $d_y>0$ branch\\
\midrule
Joint log-likelihood & $-22067.327$ & $-22067.384$\\
$\Req$ (km) & 11.55 & 12.13\\
$M$ ($\Msun$) & 2.11 & 2.14\\
$\alpha$ (deg) & 81.29 & 81.44\\
$\zeta$ (deg) & 87.59 & 87.25\\
$\boldsymbol d/\Req$ & $(0.075,-0.216,-0.074)$ & $(-0.091,0.206,0.203)$\\
$h$ (km) & 5.93 & 5.98\\
$\sigma_{\rm sys}$ (deg) & 6.06 & 6.06\\
$f_{\rm OPM}$ & 0.068 & 0.064\\
North cap: latitude, longitude (deg) & $+2.9$, $-12.5$ & $+19.9$, $+12.7$\\
North cap: $r_{99.9}$ (km), peak $k_{\rm B}T$ (keV) & 1.79, 0.124 & 1.77, 0.107\\
South cap: latitude, longitude (deg) & $-12.3$, $-167.2$ & $+4.6$, $+168.1$\\
South cap: $r_{99.9}$ (km), peak $k_{\rm B}T$ (keV) & 2.12, 0.112 & 1.55, 0.121\\
\bottomrule
\end{tabular}
\end{table}

\clearpage
\begin{figure}[!htbp]
\centering
\includegraphics[width=0.75\linewidth]{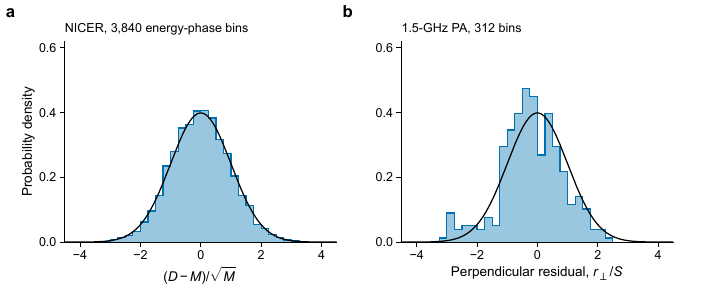}
\caption{\textbf{Residuals of the joint fit.} \textbf{a,} NICER residuals $(D-M)/\sqrt M$, where $D$ and $M$ are the observed and predicted counts, in all 3,840 energy--phase bins for the highest-likelihood joint solution, including its fitted background; their mean square is 0.95. \textbf{b,} Radio PA residuals perpendicular to the model in the $Q$--$U$ plane, $r_\perp/S$ with $S^2=\sigma_n^2+(2L\sigma_{\rm sys})^2$, in all 312 fitted bins; their mean square is 1.06. Black curves show the unit normal density.}
\label{ed:residuals}
\end{figure}

\begin{figure}[!htbp]
\centering
\includegraphics[width=\linewidth]{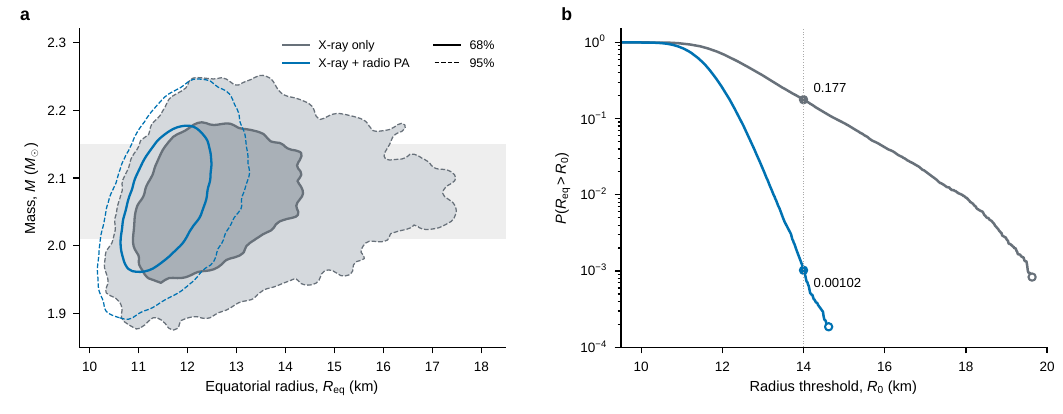}
\caption{\textbf{Mass and radius with and without radio polarization.} \textbf{a,} Mass--radius contours enclosing 68\% (solid) and 95\% (dashed) of the X-ray-only (grey, filled) and joint (blue) posteriors. The horizontal band is the central 68\% interval of the mass prior. \textbf{b,} Probability that $\Req$ exceeds $R_0$. At $R_0=14$\,km it is 0.177 for the X-ray-only and 0.00102 for the joint inference. Each curve ends (open circle) where the effective number of samples in the tail falls below 20.}
\label{ed:massradius}
\end{figure}

\begin{figure}[!htbp]
\centering
\includegraphics[width=\linewidth]{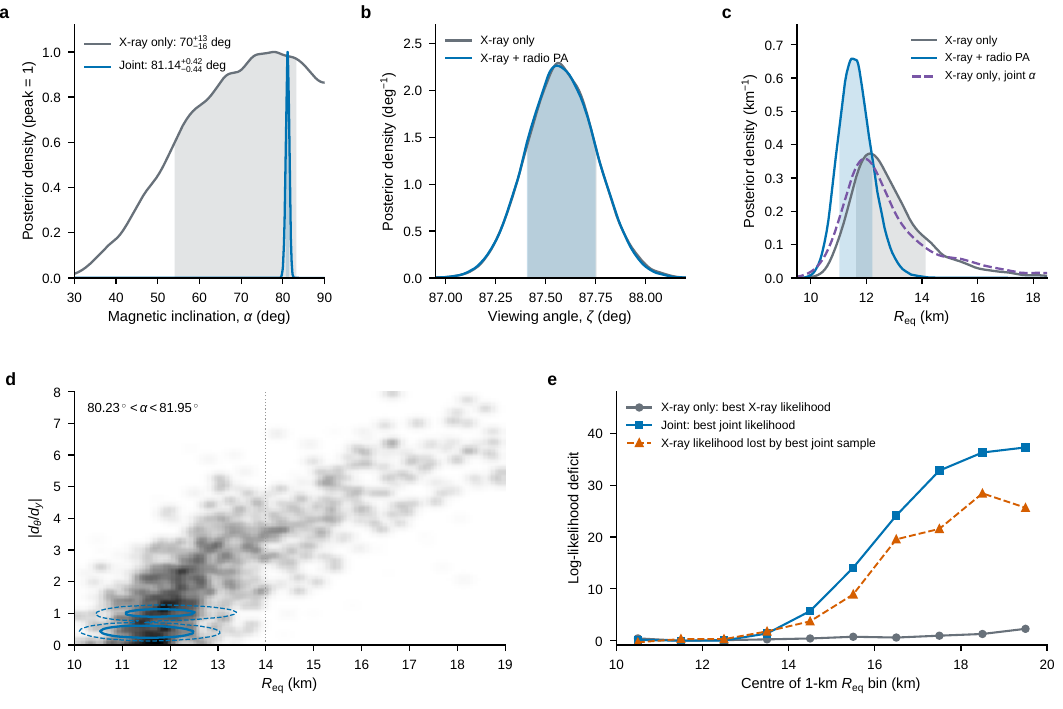}
\caption{\textbf{Where the radius information enters.} \textbf{a,} Posteriors of the magnetic inclination, normalized to their peaks. \textbf{b,} Posteriors of the viewing angle. Both inferences use the same Shapiro-delay prior, and the two curves coincide. \textbf{c,} Radius posteriors of the X-ray-only inference (grey), the joint inference (blue) and the X-ray-only inference reweighted to the $\alpha$ posterior of the joint inference (dashed). Imposing the joint inclination alone leaves $P(\Req>14\,{\rm km})=18.7\%$. \textbf{d,} Equatorial radius and the ratio $|d_\theta/d_y|$ of the displacement components perpendicular to the magnetic axis, within ($d_\theta$) and normal to ($d_y$) the plane of the spin and magnetic axes, for $80.23^\circ<\alpha<81.95^\circ$. Grey shading shows the X-ray-only posterior and blue contours enclose 68\% (solid) and 95\% (dashed) of the joint posterior. A change in emission height rescales $d_\theta$ and $d_y$ equally in the PA calculation and leaves their ratio unchanged. \textbf{e,} Log-likelihood deficits in 1-km radius bins: the X-ray likelihood of the best X-ray-only sample in each bin relative to the best overall (grey), the joint likelihood of the best joint sample in each bin relative to the best overall (blue), and the X-ray likelihood lost by the best joint sample relative to the best X-ray-only sample in the same bin (orange). Values are maxima over saved posterior samples.}
\label{ed:information}
\end{figure}

\begin{figure}[!htbp]
\centering
\includegraphics[width=\linewidth]{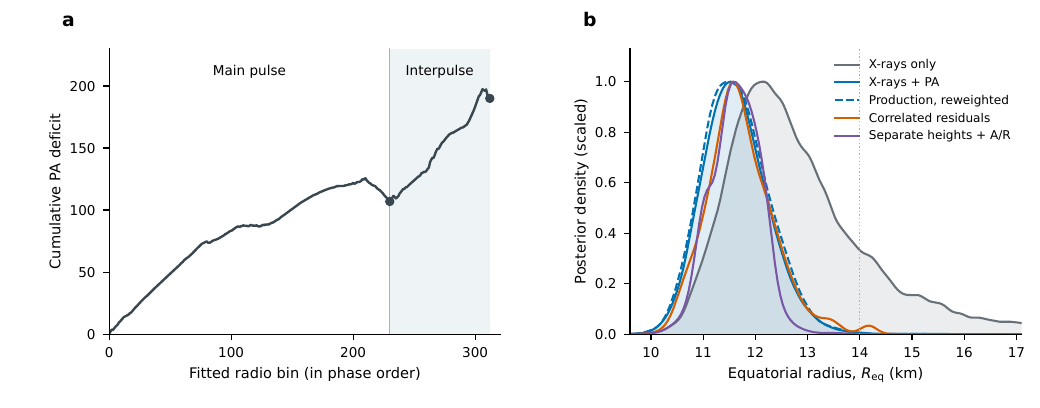}
\caption{\textbf{Robustness of the polarization constraint.} \textbf{a,} Cumulative PA log-likelihood deficit of the 14.1-km X-ray-only solution relative to the 11.6-km joint solution over the 312 fitted radio bins. The divider marks the transition from the main pulse to the interpulse. \textbf{b,} Radius posteriors from nested sampling and from reweighting with the marginal radio likelihood (Methods). A/R denotes first-order aberration and retardation. The estimated probabilities above 14\,km are 17.7\% (X-rays only), 0.10\% (X-rays plus PA), 0.07\% (production likelihood, reweighted), 0.9\% (correlated residuals) and below 0.1\% (separate heights plus A/R). }
\label{ed:robustness}
\end{figure}

\begin{figure}[!htbp]
\centering
\includegraphics[width=0.92\linewidth]{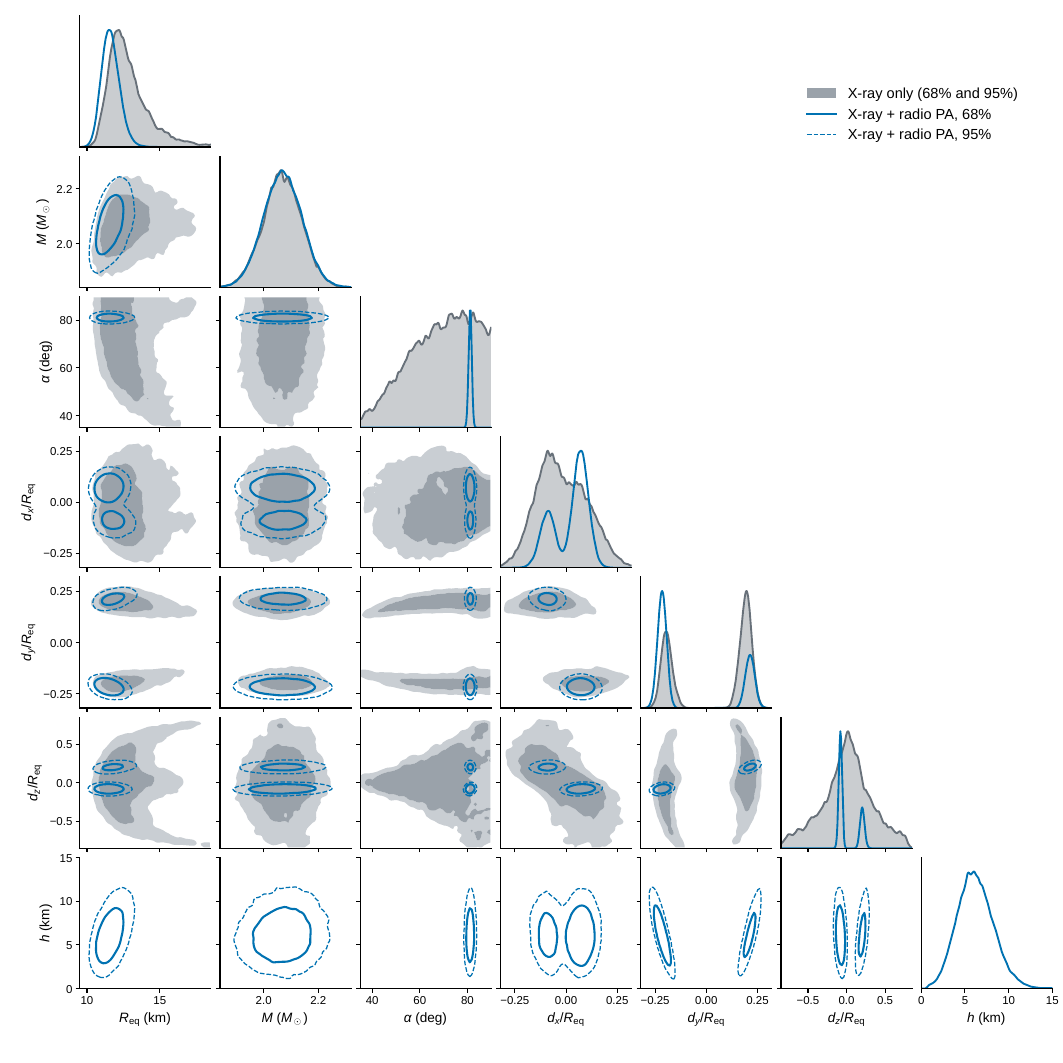}
\caption{\textbf{Posteriors of the main physical parameters.} One- and two-dimensional marginal posteriors of the equatorial radius, mass, magnetic inclination, displacement components and radio emission height for the X-ray-only (grey; filled 68\% and 95\% regions) and joint (blue; 68\% solid and 95\% dashed contours) inferences. The emission height is defined only in the joint inference. One-dimensional distributions are normalized to their peaks.}
\label{ed:corner}
\end{figure}

\begin{figure}[!htbp]
\centering
\includegraphics[width=\linewidth]{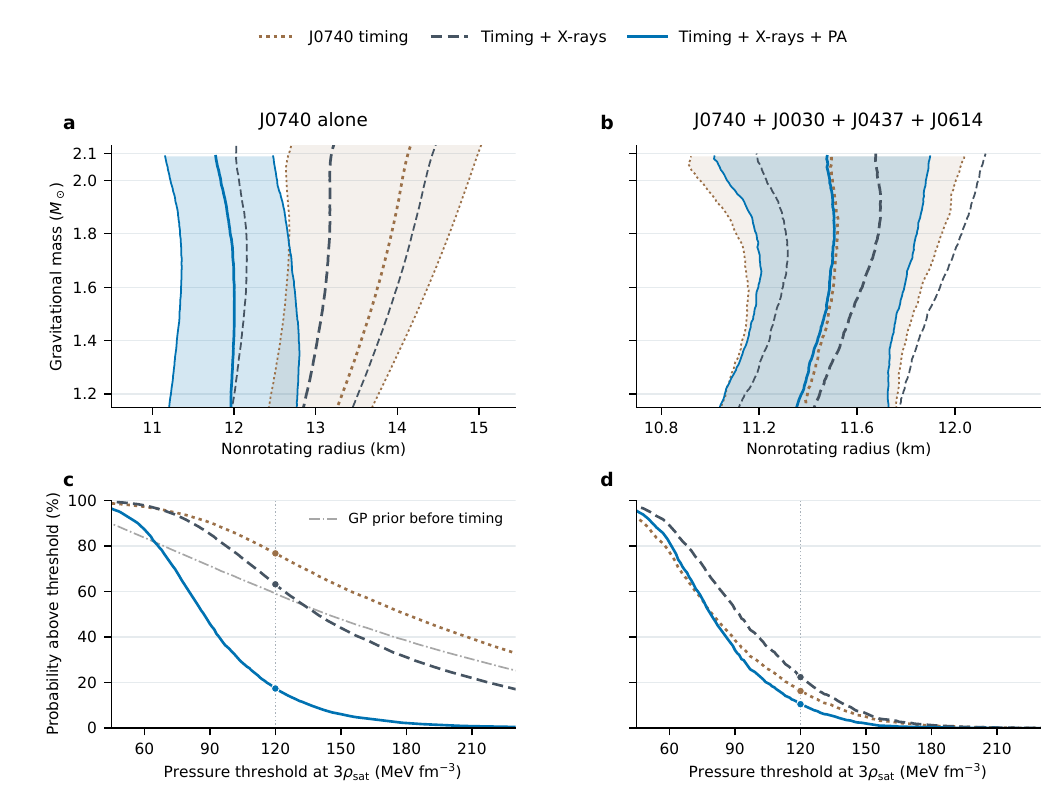}
\caption{\textbf{Radio polarization limits the high-pressure tail inferred from J0740.} J0740 contributes its timing mass (brown, dotted), timing and X-rays (grey, dashed), or timing, X-rays and radio PA (blue, solid). \textbf{a,b,} Mass--radius relations inferred from J0740 alone (\textbf{a}) and from J0740 with J0030, J0437 and J0614 (\textbf{b}). For each mass, the thick line marks the median nonrotating radius and the thin lines bound the central 68\% interval. Intervals are conditional on the EOS supporting that mass, and end when the supported posterior fraction falls below 90\%. The panels use different radius scales. \textbf{c,d,} Probability that pressure at three times nuclear saturation density exceeds the threshold on the horizontal axis, for J0740 alone (\textbf{c}) and the combined pulsars (\textbf{d}). The grey dot--dashed curve in \textbf{c} is the GP prior before timing. Dots mark the probabilities at 120\,MeV\,fm$^{-3}$.}
\label{ed:eos}
\end{figure}

\begin{figure}[!htbp]
\centering
\includegraphics[width=\linewidth]{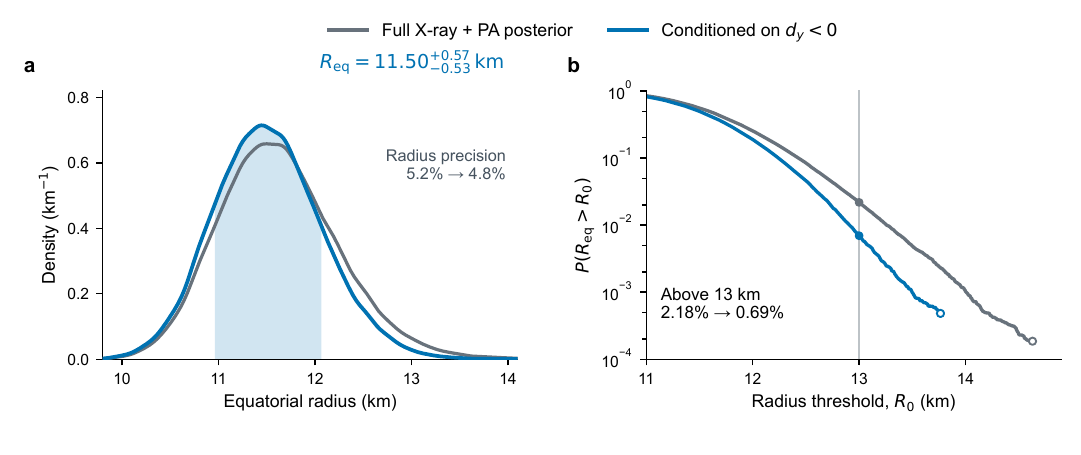}
\caption{\textbf{Radius sensitivity to selecting the
negative-displacement branch.}
The grey curves show the full X-ray--radio posterior, and the blue curves show the same posterior conditioned on $d_y<0$, with the retained weights renormalized. The conditioning retains 67.7\% of the original posterior probability and an effective sample size of 43,676. \textbf{a,} Marginal posterior distributions of the equatorial radius. The conditional result is $\Req=11.50^{+0.57}_{-0.53}\km$. Shading marks its central 68\% credible interval, which is 8.7\% narrower than that of the full posterior. The fractional half-width decreases from 5.2\% to 4.8\%. \textbf{b,} Posterior probabilities that the equatorial radius exceeds a threshold $R_0$. Above 13\,km, the probability falls from 2.18\% to 0.69\%. Each curve is displayed while its effective sample size in the tail is at least 20; open circles mark the last resolved estimates. This is a branch-selection sensitivity test of the X-ray--radio posterior under the shared timing priors, not a gamma-ray-reweighted inference.}
\label{ed:branch_radius}
\end{figure}

\begin{table}[!htbp]
\centering
\caption{\textbf{Dense-matter constraints with and without polarization.} Radii are medians with central 68\% credible intervals for nonrotating stars, conditional on the EOS supporting the stated mass. The central rest-mass density of J0740 is marginalized over the measured mass and EOS, with the spin mapping described in Methods. The pressure limit is the posterior 97.5th percentile at $3\rho_{\rm sat}$. All columns include J0740 timing.}
\label{tab:eos_results}
\small
\renewcommand{\arraystretch}{1.19}
\begin{tabular}{lrrr}
\toprule
Quantity & Timing & Timing + X-rays & \shortstack{Timing + X-rays\\+ radio PA}\\
\midrule
\multicolumn{4}{l}{\textit{J0740 alone}}\\
$R_{1.4}$ (km) & $13.56^{+0.53}_{-0.99}$ & $13.02^{+0.75}_{-0.93}$ & $12.00^{+0.80}_{-0.70}$\\
$R_{2.0}$ (km) & $14.06^{+0.82}_{-1.42}$ & $13.17^{+1.17}_{-1.11}$ & $11.84^{+0.69}_{-0.62}$\\
J0740 $\rho_{\rm c}/\rho_{\rm sat}$ & $2.09^{+1.14}_{-0.48}$ & $2.72^{+1.05}_{-0.82}$ & $3.97^{+0.83}_{-0.74}$\\
$P_{97.5}(3\rho_{\rm sat})$ (MeV\,fm$^{-3}$) & 422 & 362 & 177\\
$\Pr[P(3\rho_{\rm sat})>120\,{\rm MeV\,fm}^{-3}]$ & 76.8\% & 63.2\% & 17.4\%\\
\midrule
\multicolumn{4}{l}{\textit{J0740 + J0030 + J0437 + J0614}}\\
$R_{1.4}$ (km) & $11.46^{+0.34}_{-0.33}$ & $11.54^{+0.31}_{-0.29}$ & $11.44^{+0.30}_{-0.29}$\\
$R_{2.0}$ (km) & $11.50^{+0.50}_{-0.54}$ & $11.69^{+0.41}_{-0.46}$ & $11.49^{+0.39}_{-0.42}$\\
J0740 $\rho_{\rm c}/\rho_{\rm sat}$ & $4.01^{+1.10}_{-0.76}$ & $3.68^{+0.75}_{-0.56}$ & $3.99^{+0.75}_{-0.58}$\\
$P_{97.5}(3\rho_{\rm sat})$ (MeV\,fm$^{-3}$) & 164 & 168 & 147\\
$\Pr[P(3\rho_{\rm sat})>120\,{\rm MeV\,fm}^{-3}]$ & 16.3\% & 22.4\% & 10.5\%\\
\bottomrule
\end{tabular}
\end{table}


\begin{thebibliography}{99}
\bibitem{LattimerPrakash2001} Lattimer, J. M. \& Prakash, M. Neutron star structure and the equation of state. \textit{Astrophys. J.} \textbf{550}, 426--442 (2001).
\bibitem{OzelFreire2016} \"Ozel, F. \& Freire, P. Masses, radii, and the equation of state of neutron stars. \textit{Annu. Rev. Astron. Astrophys.} \textbf{54}, 401--440 (2016).
\bibitem{Watts2016} Watts, A. L. et al. Colloquium: measuring the neutron star equation of state using x-ray timing. \textit{Rev. Mod. Phys.} \textbf{88}, 021001 (2016).
\bibitem{Bogdanov2019} Bogdanov, S. et al. Constraining the neutron star mass--radius relation and dense matter equation of state with NICER. II. Emission from hot spots on a rapidly rotating neutron star. \textit{Astrophys. J. Lett.} \textbf{887}, L26 (2019).
\bibitem{Annala_2020}
Annala, E. et al.
Evidence for quark-matter cores in massive neutron stars.
\textit{Nat. Phys.} \textbf{16}, 907--910 (2020).
\bibitem{Baym_2018}
Baym, G. et al.
From hadrons to quarks in neutron stars: a review.
\textit{Rep. Prog. Phys.} \textbf{81}, 056902 (2018).
\bibitem{Demorest2010} Demorest, P. B., Pennucci, T., Ransom, S. M., Roberts, M. S. E. \& Hessels, J. W. T. A two-solar-mass neutron star measured using Shapiro delay. \textit{Nature} \textbf{467}, 1081--1083 (2010).
\bibitem{Antoniadis2013} Antoniadis, J. et al. A massive pulsar in a compact relativistic binary. \textit{Science} \textbf{340}, 1233232 (2013).
\bibitem{RudermanSutherland1975} Ruderman, M. A. \& Sutherland, P. G. Theory of pulsars: polar gaps, sparks, and coherent microwave radiation. \textit{Astrophys. J.} \textbf{196}, 51--72 (1975).
\bibitem{HardingMuslimov2001} Harding, A. K. \& Muslimov, A. G. Pulsar polar cap heating and surface thermal X-ray emission. I. Curvature radiation pair fronts. \textit{Astrophys. J.} \textbf{556}, 987--1001 (2001).
\bibitem{Gralla2017} Gralla, S. E., Lupsasca, A. \& Philippov, A. Inclined pulsar magnetospheres in general relativity: polar caps for the dipole, quadrudipole, and beyond. \textit{Astrophys. J.} \textbf{851}, 137 (2017).
\bibitem{Lockhart2019} Lockhart, W., Gralla, S. E., \"Ozel, F. \& Psaltis, D. X-ray light curves from realistic polar cap models: inclined pulsar magnetospheres and multipole fields. \textit{Mon. Not. R. Astron. Soc.} \textbf{490}, 1774--1783 (2019).
\bibitem{HuangChen2025} Huang, C. \& Chen, A. Y. Physics-motivated models of pulsar X-ray hotspots: off-center dipole configurations. \textit{Astrophys. J.} \textbf{991}, 90 (2025).
\bibitem{ZhouHuang2026}
Zhou, T. \& Huang, C.
GPU-accelerated X-ray pulse profile modeling.
Astron. Astrophys. \textbf{709}, A111 (2026).
\bibitem{Huang_2026} Huang, C. First-principles polar-cap currents in multipolar pulsar magnetospheres. \textit{Astrophys. J.} \textbf{999}, 204 (2026).
\bibitem{RadhakrishnanCooke1969} Radhakrishnan, V. \& Cooke, D. J. Magnetic poles and the polarization structure of pulsar radiation. \textit{Astrophys. Lett.} \textbf{3}, 225 (1969).
\bibitem{P_tri_2016} P\'etri, J. Polarized emission from an off-centred dipole. \textit{Mon. Not. R. Astron. Soc.} \textbf{466}, L73--L77 (2017).
\bibitem{Chen_2020} Chen, A. Y., Yuan, Y. \& Vasilopoulos, G. A numerical model for the multiwavelength lightcurves of PSR J0030+0451. \textit{Astrophys. J. Lett.} \textbf{893}, L38 (2020).
\bibitem{Petri2025} P\'etri, J. et al. A double dipole geometry for PSR J0740+6620. \textit{Astron. Astrophys.} \textbf{701}, A39 (2025).
\bibitem{Petri2023}
Pétri, J. et al.
Constraining the magnetic field geometry of the millisecond pulsar PSR J0030+0451 from joint radio, thermal X-ray, and $\gamma$-ray emission.
Astron. Astrophys. \textbf{680}, A93 (2023).
\bibitem{Petri2026J0437}
Pétri, J. et al.
Multi-wavelength emission modelling of PSR J0437--4715.
Astron. Astrophys. \textbf{708}, A328 (2026).
\bibitem{Taiyebah2026}
Taiyebah, F. et al.
Multipolar magnetic-field inference for PSR J0740+6620 with neural-network-accelerated NICER pulse-profile modeling.
Preprint at https://arxiv.org/abs/2606.30886 (2026).
\bibitem{Petri2024FF}
Pétri, J.
Multi-wavelength pulse profiles from the force-free neutron star magnetosphere.
Astron. Astrophys. \textbf{687}, A169 (2024).

\bibitem{Qi2026}
Qi, L. et al.
Multiwavelength analysis of PSR J0437-4715 with pulse profile modeling.
Astrophys. J. \textbf{1002}, 145 (2026).

\bibitem{Cromartie2020} Cromartie, H. T. et al. Relativistic Shapiro delay measurements of an extremely massive millisecond pulsar. \textit{Nat. Astron.} \textbf{4}, 72--76 (2020).
\bibitem{Fonseca_2021} Fonseca, E. et al. Refined mass and geometric measurements of the high-mass PSR J0740+6620. \textit{Astrophys. J. Lett.} \textbf{915}, L12 (2021).
\bibitem{Gendreau2016} Gendreau, K. C. et al. The Neutron star Interior Composition Explorer (NICER): design and development. \textit{Proc. SPIE} \textbf{9905}, 99051H (2016).
\bibitem{Riley2021} Riley, T. E. et al. A NICER view of the massive pulsar PSR J0740+6620 informed by radio timing and XMM-Newton spectroscopy. \textit{Astrophys. J. Lett.} \textbf{918}, L27 (2021).
\bibitem{Miller2021} Miller, M. C. et al. The radius of PSR J0740+6620 from NICER and XMM-Newton data. \textit{Astrophys. J. Lett.} \textbf{918}, L28 (2021).
\bibitem{Salmi_2024} Salmi, T. et al. The radius of the high-mass pulsar PSR J0740+6620 with 3.6 yr of NICER data. \textit{Astrophys. J.} \textbf{974}, 294 (2024).
\bibitem{Dittmann2024} Dittmann, A. J. et al. A more precise measurement of the radius of PSR J0740+6620 using updated NICER data. \textit{Astrophys. J.} \textbf{974}, 295 (2024).
\bibitem{Huang2026j0740} Huang, C., Salmi, T. \& Chen, A. Y. Joint mass--radius and magnetic-geometry inference of PSR J0740+6620. Preprint at \url{https://arxiv.org/abs/2609.37928} (2026).
\bibitem{Ho2009} Ho, W. C. G. \& Heinke, C. O. A neutron star with a carbon atmosphere in the Cassiopeia A supernova remnant. \textit{Nature} \textbf{462}, 71--73 (2009).
\bibitem{Morsink_2007} Morsink, S. M., Leahy, D. A., Cadeau, C. \& Braga, J. The oblate Schwarzschild approximation for light curves of rapidly rotating neutron stars. \textit{Astrophys. J.} \textbf{663}, 1244--1251 (2007).
\bibitem{Wahl_2022} Wahl, H. M. et al. The NANOGrav 12.5 yr data set: polarimetry and Faraday rotation measures from observations of millisecond pulsars with the Green Bank Telescope. \textit{Astrophys. J.} \textbf{926}, 168 (2022).
\bibitem{Cerutti2016} Cerutti, B., Philippov, A. A. \& Spitkovsky, A. Modelling high-energy pulsar light curves from first principles. \textit{Mon. Not. R. Astron. Soc.} \textbf{457}, 2401--2414 (2016).
\bibitem{PhilippovSpitkovsky2018} Philippov, A. A. \& Spitkovsky, A. Ab initio pulsar magnetosphere: particle acceleration in oblique rotators and high-energy emission modeling. \textit{Astrophys. J.} \textbf{855}, 94 (2018).
\bibitem{Kalapotharakos2018} Kalapotharakos, C., Brambilla, G., Timokhin, A., Harding, A. K. \& Kazanas, D. Three-dimensional kinetic pulsar magnetosphere models: connecting to gamma-ray observations. \textit{Astrophys. J.} \textbf{857}, 44 (2018).
\bibitem{Spitkovsky2006} Spitkovsky, A. Time-dependent force-free pulsar magnetospheres: axisymmetric and oblique rotators. \textit{Astrophys. J. Lett.} \textbf{648}, L51--L54 (2006).
\bibitem{Smith_2023} Smith, D. A. et al. The third Fermi Large Area Telescope catalog of gamma-ray pulsars. \textit{Astrophys. J.} \textbf{958}, 191 (2023).
\bibitem{Kini2026} Kini, Y. et al. A NICER view of PSR J0030+0451: updated constraints from six years of NICER observations. \textit{Astrophys. J.} \textbf{1005}, 201 (2026).
\bibitem{Stammler2026} Stammler, P. et al. A multi-wavelength view of PSR J0437--4715 with NICER and other missions: radius measurements from far-ultraviolet to hard X-ray pulse profile modeling. Preprint at \url{https://arxiv.org/abs/2610.41846} (2026).
\bibitem{Mauviard2025} Mauviard, L. et al. A NICER view of the $1.4\,\Msun$ edge-on pulsar PSR J0614--3329. \textit{Astrophys. J.} \textbf{995}, 60 (2025).
\bibitem{Bilous2019} Bilous, A. V. et al. A NICER view of PSR J0030+0451: evidence for a global-scale multipolar magnetic field. \textit{Astrophys. J. Lett.} \textbf{887}, L23 (2019).
\bibitem{Kalapotharakos2021} Kalapotharakos, C., Wadiasingh, Z., Harding, A. K. \& Kazanas, D. The multipolar magnetic field of the millisecond pulsar PSR J0030+0451. \textit{Astrophys. J.} \textbf{907}, 63 (2021).
\bibitem{Petri2026Resistive}
Pétri, J.
Multi-wavelength emission in resistive pulsar magnetospheres.
Astron. Astrophys. \textbf{706}, A215 (2026).
\end{thebibliography}

\begin{thebibliography}{99}
\makeatletter\setcounter{NAT@ctr}{46}\makeatother

\bibitem{AlGendy_2014} AlGendy, M. \& Morsink, S. M. Universality of the acceleration due to gravity on the surface of a rapidly rotating neutron star. \textit{Astrophys. J.} \textbf{791}, 78 (2014).
\bibitem{Salmi2024data} Salmi, T. et al. Data and software for: The radius of the high-mass pulsar PSR J0740+6620 with 3.6 yr of NICER data. \textit{Zenodo} \url{https://doi.org/10.5281/zenodo.10519473} (2024).
\bibitem{Wilms2000} Wilms, J., Allen, A. \& McCray, R. On the absorption of X-rays in the interstellar medium. \textit{Astrophys. J.} \textbf{542}, 914--924 (2000).
\bibitem{van_Straten_2010} van Straten, W., Manchester, R. N., Johnston, S. \& Reynolds, J. E. PSRCHIVE and PSRFITS: definition of the Stokes parameters and instrumental basis conventions. \textit{Publ. Astron. Soc. Aust.} \textbf{27}, 104 (2010).
\bibitem{Blaskiewicz1991} Blaskiewicz, M., Cordes, J. M. \& Wasserman, I. A relativistic model of pulsar polarization. \textit{Astrophys. J.} \textbf{370}, 643--669 (1991).
\bibitem{HibschmanArons2001} Hibschman, J. A. \& Arons, J. Polarization sweeps in rotation-powered pulsars. \textit{Astrophys. J.} \textbf{546}, 382--393 (2001).
\bibitem{CraigRomani2012} Craig, H. A. \& Romani, R. W. Altitude limits for rotating vector model fitting of pulsar polarization. \textit{Astrophys. J.} \textbf{755}, 137 (2012).
\bibitem{WangLaiHan2010} Wang, C., Lai, D. \& Han, J. L. Polarization changes of pulsars due to wave propagation through magnetospheres. \textit{Mon. Not. R. Astron. Soc.} \textbf{403}, 569 (2010).
\bibitem{Skilling2006} Skilling, J. Nested sampling for general Bayesian computation. \textit{Bayesian Anal.} \textbf{1}, 833--859 (2006).
\bibitem{buchner2021} Buchner, J. UltraNest -- a robust, general purpose Bayesian inference engine. \textit{J. Open Source Softw.} \textbf{6}, 3001 (2021).
\bibitem{DyksHarding2004} Dyks, J. \& Harding, A. K. Rotational sweepback of magnetic field lines in geometrical models of pulsar radio emission. \textit{Astrophys. J.} \textbf{614}, 869--880 (2004).
\bibitem{TierneyKadane1986} Tierney, L. \& Kadane, J. B. Accurate approximations for posterior moments and marginal densities. \textit{J. Am. Stat. Assoc.} \textbf{81}, 82--86 (1986).
\bibitem{Kong2003} Kong, A., McCullagh, P., Meng, X.-L., Nicolae, D. \& Tan, Z. A theory of statistical models for Monte Carlo integration. \textit{J. R. Stat. Soc. B} \textbf{65}, 585--604 (2003).
\bibitem{Atwood2009} Atwood, W. B. et al. The Large Area Telescope on the Fermi Gamma-ray Space Telescope mission. \textit{Astrophys. J.} \textbf{697}, 1071--1102 (2009).
\bibitem{LandryEssick2019} Landry, P. \& Essick, R. Nonparametric inference of the neutron star equation of state from gravitational wave observations. \textit{Phys. Rev. D} \textbf{99}, 084049 (2019).
\bibitem{Read2009} Read, J. S., Lackey, B. D., Owen, B. J. \& Friedman, J. L. Constraints on a phenomenologically parametrized neutron-star equation of state. \textit{Phys. Rev. D} \textbf{79}, 124032 (2009).
\bibitem{DouchinHaensel2001} Douchin, F. \& Haensel, P. A unified equation of state of dense matter and neutron star structure. \textit{Astron. Astrophys.} \textbf{380}, 151--167 (2001).
\bibitem{Tolman1939} Tolman, R. C. Static solutions of Einstein\textquoteright s field equations for spheres of fluid. \textit{Phys. Rev.} \textbf{55}, 364--373 (1939).
\bibitem{OppenheimerVolkoff1939} Oppenheimer, J. R. \& Volkoff, G. M. On massive neutron cores. \textit{Phys. Rev.} \textbf{55}, 374--381 (1939).
\bibitem{Lindblom1992} Lindblom, L. Determining the nuclear equation of state from neutron-star masses and radii. \textit{Astrophys. J.} \textbf{398}, 569--573 (1992).
\bibitem{KonstantinouMorsink2022} Konstantinou, A. \& Morsink, S. M. Universal relations for the increase in the mass and radius of a rotating neutron star. \textit{Astrophys. J.} \textbf{934}, 139 (2022).
\bibitem{Beloborodov2002} Beloborodov, A. M. Gravitational bending of light near compact objects. \textit{Astrophys. J. Lett.} \textbf{566}, L85--L88 (2002).
\end{thebibliography}
\end{document}